%% file: main.tex
\pdfoutput=1
\documentclass[11pt]{article}

\usepackage[margin=1in]{geometry}
\usepackage[T1]{fontenc}
\usepackage[utf8]{inputenc}
\usepackage{lmodern}
\usepackage{amsmath,amssymb,amsthm}
\usepackage{booktabs}
\usepackage{enumitem}
\usepackage{graphicx}
\usepackage{tikz}
\usetikzlibrary{backgrounds}
\usepackage[numbers,sort&compress]{natbib}
\usepackage[colorlinks=true,linkcolor=blue,citecolor=blue,urlcolor=blue]{hyperref}

\newtheorem{proposition}{Proposition}
\newtheorem{lemma}{Lemma}
\newtheorem{theorem}{Theorem}

\newcommand{\R}{\mathbb{R}}
\newcommand{\rank}{\operatorname{rank}}
\newcommand{\col}{\operatorname{col}}

\title{Globally Optimal Mode Ordering for Tensor Trains via Subset Dynamic Programming}
\author{%
  Duc P. Truong$^{1}$\thanks{Corresponding author: Duc P. Truong. Email: dptruong@lanl.gov.} ,
  Erik Skau$^{2}$,
  Rujeko Chinomona$^{1}$\\[0.75em]
  \footnotesize $^{1}$Theoretical Division, Los Alamos National Laboratory\\
  \footnotesize $^{2}$Computing, Algorithms, and Inference Division, Los Alamos National Laboratory
}
\date{December 2026}

\begin{document}
\maketitle

\begin{abstract}
The storage of a tensor train (TT) depends on the order in which the modes
are arranged. We study the problem of finding the order that minimizes the
number of core entries of an exact TT. Because the minimal rank at a cut depends
only on the set of modes to its left, this is a shortest-path problem on the
lattice of mode subsets, and dynamic programming solves it in $O(d\,2^d)$
operations once the cut ranks are known. A symmetry of the lattice lets a best-first
search certify the optimum after expanding only subsets reachable at no more
than half of the optimal cost. We prove that the problem is NP-hard for tensors
specified implicitly, as indicators of linear codes given by generator matrices.
We then use exact optima to assess greedy ordering. For tensors that sample a
quadratic form on a symmetric product grid, we derive all cut ranks and singular
values in closed form. For forms with generic dense diagonal blocks, we determine
all optimal orders and show that, on the two-point grid, a standard greedy rule
has no constant approximation factor under any tie-breaking. On tensors built
from published models, the greedy rule of Tichavsk\'y and Straka is optimal for
five small Bayesian networks but $9$ to $18\%$ above the optimum for four power
grids.
\end{abstract}

\section{Introduction}
\begin{figure}[t]
\centering
\input{figures/fig_tt_ordering}
\caption{Two orders of $X_{i_1i_2i_3i_4}=\delta_{i_1i_3}\delta_{i_2i_4}$ with mode sizes $n$.
(a) Exact TTs, with bonds labeled by the TT-ranks. (b) Orders as paths from $\varnothing$ to $[4]=\{1,2,3,4\}$; a step from $S$
to $S\cup\{j\}$ costs $r(S)\cdot n\cdot r(S\cup\{j\})$, where $r(S)$ is the rank of the cut between $S$ and
the other modes. Dashed: natural order. Solid: an optimal order.}
\label{fig:ttorder}
\end{figure}
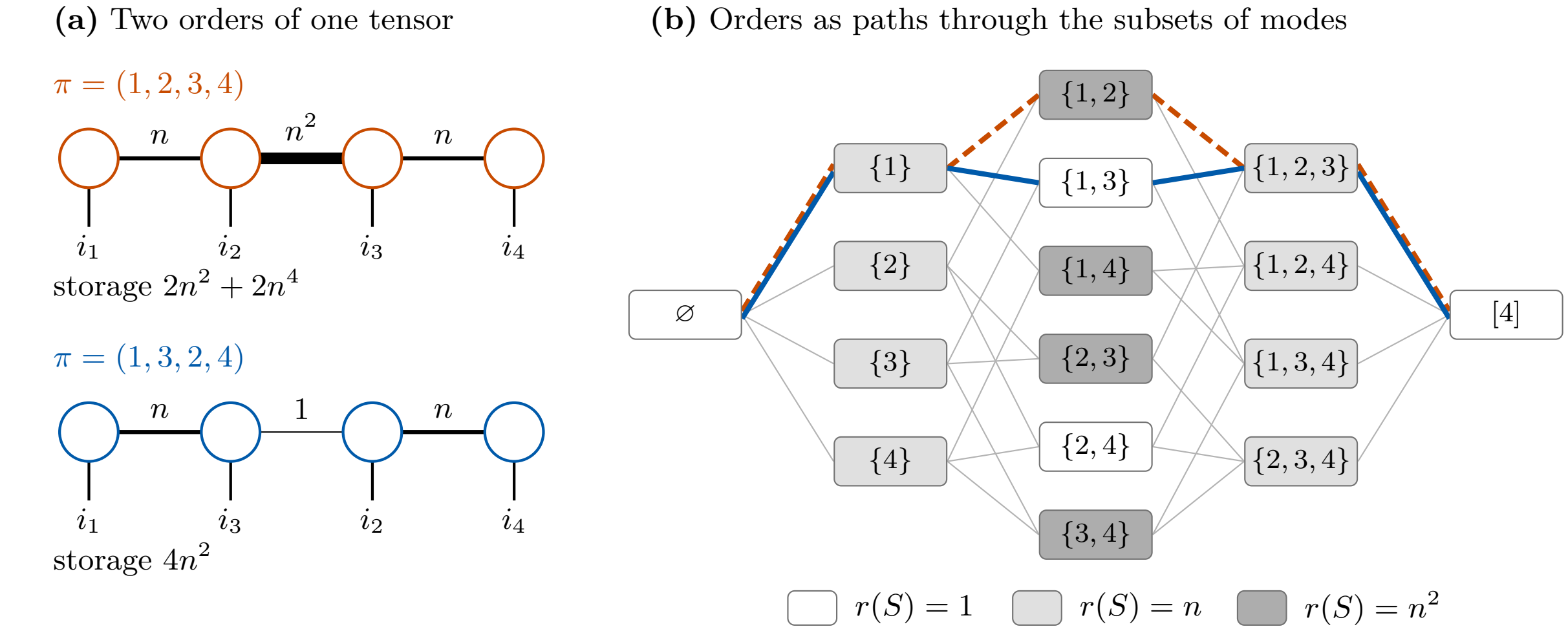

Tensor trains compress a high-order tensor into a chain of third-order cores
once an order of the modes has been chosen \cite{oseledets2011tensor}. The
order fixes the bipartitions at which the tensor is cut, and hence the TT-ranks
and the number of stored parameters. A poor order can hide a compact
representation, as in the example of Figure~\ref{fig:ttorder}a.
The effect is also large in practice. In a TT solver for the Vlasov--Maxwell system \cite{chinomona2026}, the fastest of twelve
tested orders gave $2.6$ to $12.3$ times higher mean compression than the slowest, depending on the problem and the
grid, and the best order differed from problem to problem.

A tensor with $d$ modes has $d!$ orders, already more than $10^{18}$ for $d=20$, so
comparing all of them is feasible only for small $d$. Existing methods therefore
examine only a few orders. Greedy methods build one order mode by mode and never revisit a
choice \cite{tichavsky2025optimizing}; local search methods start from a given order and improve it by
small rearrangements \cite{watanabe2025site}. Neither guarantees an optimal order. The closest
prior work is the method of Tichavsk\'y and Straka
\cite{tichavsky2025optimizing}, which places one mode at a time, preferring
the smallest next TT-rank and, among equal ranks, the smallest retained
singular value. Its authors state that they do not prove optimality. Without
a reference solution it is hard to say how far such a method is from the best
order, or why.

The minimal TT-rank after placing $k$ modes is the rank of the unfolding
that separates those modes from the rest. It depends on which modes have been
placed, not on their order. Every order is therefore a path through the
lattice of mode subsets (Figure~\ref{fig:ttorder}b), its storage is a sum of edge costs, and a cheapest
path can be found by dynamic programming over $2^d$ subsets instead of $d!$
permutations. Dynamic programs of this kind are classical
\cite{heldkarp1962,friedman1990,bodlaender2012}; what is needed here is the
fact that TT storage fits the scheme exactly, which follows from standard TT
theory.

\medskip
\noindent Our contributions are the following.
\begin{enumerate}[leftmargin=*,topsep=\medskipamount,itemsep=2pt,parsep=0pt]
  \item We formulate minimum-storage exact TT ordering as a shortest-path
    problem on the subset lattice, with a proof of global optimality
    (Theorem~\ref{thm:global}). The dynamic program itself and the TT-rank
   characterization behind it are standard, and subset search and hardness results are known for the related problem of minimizing the largest rank
    \cite{bhargava2024,ramya2025}. We are not aware of an exact algorithm for total TT storage.
  \item We show that a search which expands only subsets reachable at no more than half of the optimal cost is
    enough for a certificate (Proposition~\ref{prop:half}), and that
    the ordering problem is NP-hard for tensors given by a generator matrix of a linear code
    (Theorem~\ref{thm:hard}).
  \item For quadratic forms sampled on symmetric product grids, with arbitrary mode sizes, we give a
    closed form for all cut ranks and singular values
    (Proposition~\ref{prop:closed}). It makes exact optima computable at
    $d=20$ in seconds.
  \item We show that, for equal mode sizes, the Tichavsk\'y--Straka rule and
    greedy minimization of the storage increment have the same primary
    criterion (Proposition~\ref{prop:same}), so that statements about all
    tie branches cover both.
  \item For $Q$ with any number of generic dense diagonal blocks of size at least four we characterize the optimal orders
    (Theorem~\ref{thm:blocksopt}) and prove when greedy ordering must fail
    (Theorem~\ref{thm:blocks2}) and how badly it can fail
    (Theorem~\ref{thm:blocks3}), independently of seeds, labels
    and tolerances. In particular, on the two-point grid it has no constant approximation
    factor under any tie-breaking.
  \item We compare greedy rules with certified optima up to $d=20$ on the
    two-point grid and on the nine-point grid of
    \cite{tichavsky2025optimizing}, under random relabeling of the modes, and at $d=16$ for ten interaction patterns and for
    unequal mode sizes. Results
    under one fixed labeling can be misleading: on tridiagonal forms the
    lowest-label tie rule succeeds in every run with the natural labels and in
    $1.5\%$ of runs with random labels ($d=20$, two-point grid). We also measure how far a beam search and an insertion search repair the
    greedy result. Nine published models, power grids and Bayesian networks, test the methods outside synthetic data.
\end{enumerate}

The scope is the exact-rank model. Sequential TT-SVD with truncation is a
related but different problem, because an early truncation can change the
rank seen at a later cut; Section~\ref{sec:approx} makes the distinction
precise, and we do not claim to solve the approximate problem.

\section{Background and Problem Formulation}
\subsection{Tensor trains, mode orderings, and TT storage}
Let $X\in\R^{n_1\times\cdots\times n_d}$ be a nonzero $d$-way tensor and
let $\pi=(\pi_1,\ldots,\pi_d)$ be a permutation of $[d]=\{1,\ldots,d\}$. We
write $X^\pi$ for the tensor obtained from $X$ by placing, in TT position
$k$, the physical mode $\pi_k$: that is, $X^\pi$ is $d$-way with mode
sizes $(n_{\pi_1},\ldots,n_{\pi_d})$ and
\[
X^\pi_{i_1,\ldots,i_d} = X_{j_1,\ldots,j_d},
\qquad
j_{\pi_k}=i_k \ \text{for } k=1,\ldots,d.
\]
Equivalently, $\pi_k$ is the original mode index placed at TT position
$k$, and $\pi_k^{-1}$ would instead denote the TT position of original
mode $k$; throughout this paper $\pi$ always denotes the position-to-mode
map above, and this convention is used identically in the implementation,
in all reported permutations, and in every figure. An exact TT
representation of $X^\pi$ has cores
\[
G_k^\pi\in\R^{r_{k-1}^\pi\times n_{\pi_k}\times r_k^\pi},
\qquad r_0^\pi=r_d^\pi=1,
\]
with $X^\pi_{i_1,\ldots,i_d}=G_1^\pi(i_1)G_2^\pi(i_2)\cdots G_d^\pi(i_d)$
(matrix products over the bond indices). The bond dimensions $r_k^\pi$ are the \emph{TT-ranks} of the
representation. Its dense core-entry count is
\begin{equation}
P_{\mathrm{exact}}(\pi):=\min\left\{\sum_{k=1}^{d}\rho_{k-1}n_{\pi_k}\rho_k:
\begin{array}{l}\text{the cores of an exact TT representation of }X^\pi\\
\text{have TT-ranks }\rho_0=\rho_d=1,\rho_1,\ldots,\rho_{d-1}\end{array}\right\}.
\label{eq:storage}
\end{equation}
Thus $P_{\mathrm{exact}}(\pi)$ is the minimum dense core-entry count among
all exact TT representations of $X^\pi$. For an attaining representation,
this is the standard TT parameter count: the number of scalar entries
stored across all $d$ cores if each core is stored densely. It is
\emph{not} the TT manifold dimension, a gauge-fixed degrees-of-freedom
count, sparse-core storage, or compressed metadata size; those are
different, related quantities that this paper does not optimize. The
exact mode-ordering objective minimizes Eq.~\eqref{eq:storage} over
$\pi\in\mathfrak S_d$ (the symmetric group on $[d]$):
\begin{equation}
\pi^\star=\arg\min_{\pi\in\mathfrak S_d}P_{\mathrm{exact}}(\pi).
\label{eq:exact-problem}
\end{equation}
Section~\ref{sec:approx} discusses the related, but distinct, tolerance-constrained
approximate problem, in which a possibly truncated TT core
count is instead evaluated after sequential TT-SVD truncation to a target
relative error.

\subsection{Vocabulary for exactness}
\label{sec:vocab}
We keep three notions apart.
\begin{itemize}[leftmargin=*]
\item \textbf{Exact rank}: $r(S)=\rank(X_{S\mid S^c})$, a property of $X$ alone.
\item \textbf{Exact optimization for a given rank table}: the dynamic program
  of Section~\ref{sec:dp} returns the minimum of the path cost defined by
  whatever table it is given. That minimum equals
  $\min_\pi P_{\mathrm{exact}}(\pi)$ if the table holds the exact
  ranks; with wrong ranks it certifies nothing about $X$.
\item \textbf{Numerical rank}: an estimate of $r(S)$ computed in floating-point
  arithmetic with a tolerance.
\end{itemize}

\section{Exact Mode-Ordering Theory}
\label{sec:theory}

\subsection{Subset cut ranks}
For $S\subseteq[d]$, let $S^c=[d]\setminus S$ and let $X_{S\mid S^c}$
denote the unfolding of $X$ with row modes $S$ (in any fixed internal
order) and column modes $S^c$ (in any fixed internal order). Reordering
the modes within $S$ or within $S^c$ only permutes rows or columns of
$X_{S\mid S^c}$ and therefore does not change its rank. We may thus define,
unambiguously,
\begin{equation}
r(S):=\rank(X_{S\mid S^c}),
\label{eq:subset-rank}
\end{equation}
with $r(S)=r(S^c)$ by symmetry of the bipartition, and
$r(\varnothing)=r([d])=1$ for nonzero $X$.

\subsection{Fixed-order TT-rank characterization}
\label{sec:fixed-order-lemma}
The connection between cut ranks and TT-ranks for a \emph{fixed}
ordering is standard TT theory
\cite{oseledets2011tensor,grasedyck2010hierarchical}, but the mode-ordering
optimality theorem below rests on it, so we give a short, self-contained
argument rather than relying on citation alone. We do not claim any
novelty for this subsection; it is included so the paper's central
theorem does not depend on an external simultaneous-minimality claim that
is easy to state imprecisely.

Fix $\pi$ and, for $k=0,\ldots,d$, write $S_k=\{\pi_1,\ldots,\pi_k\}$
($S_0=\varnothing$, $S_d=[d]$) for the set of physical modes in the first $k$ TT
positions, and let $A_k$ be the unfolding of $X^\pi$ whose rows are indexed by
positions $1,\ldots,k$ and whose columns are indexed by positions $k+1,\ldots,d$. Note $\rank(A_k)=r(S_k)$ by
Eq.~\eqref{eq:subset-rank}, since $A_k$ is (up to the row/column
relabeling that does not affect rank) the same matrix as $X_{S_k\mid
S_k^c}$.

\begin{lemma}[Lower bound: any exact TT-rank dominates the cut rank]
\label{lem:lower}
If $X^\pi$ admits an exact TT representation with TT-ranks
$\rho_0,\ldots,\rho_d$ ($\rho_0=\rho_d=1$), then $\rho_k\ge \rank(A_k)$
for every $k=0,\ldots,d$.
\end{lemma}
\begin{proof}
Contracting the first $k$ cores of the TT against the last $d-k$ cores
along the bond of size $\rho_k$ exhibits $A_k=L_kR_k$ with
$L_k\in\R^{(\prod_{i\le k}n_{\pi_i})\times\rho_k}$ and
$R_k\in\R^{\rho_k\times(\prod_{i>k}n_{\pi_i})}$: $L_k$ collects the first
$k$ cores contracted along their shared bonds, reshaped so the bond of
size $\rho_k$ is the column index, and $R_k$ collects the remaining cores
analogously. Since $A_k$ factors through a space of dimension $\rho_k$,
$\rank(A_k)=\rank(L_kR_k)\le\rho_k$.
\end{proof}

\begin{lemma}[Simultaneous attainability]
\label{lem:attain}
There exists a single exact TT representation of $X^\pi$ whose TT-ranks
satisfy $\rho_k=\rank(A_k)$ for every $k=0,\ldots,d$ simultaneously.
\end{lemma}
\begin{proof}
The unfoldings are nested. For a fixed suffix index, the column of $A_k$
is formed by stacking, over the mode-$\pi_k$ index, the corresponding
columns of $A_{k-1}$. Thus each block of that stacked column lies in
$\col(A_{k-1})$, which gives
\[
\col(A_k)\subseteq \col(A_{k-1})\otimes \R^{n_{\pi_k}},
\]
where the tensor-product space is identified with vectors whose
mode-$\pi_k$ blocks each belong to $\col(A_{k-1})$. This proves the
inclusion and makes explicit how columns of adjacent unfoldings are
related.

Set $U_0=1$. For $k=1,\ldots,d-1$, choose
$U_k\in\R^{(\prod_{i\le k}n_{\pi_i})\times\rho_k}$ whose columns form a
basis of $\col(A_k)$, where $\rho_k:=\rank(A_k)$. By the inclusion
above, each column of $U_k$ lies in
$\col(U_{k-1})\otimes\R^{n_{\pi_k}}$, so there is a coefficient matrix
$G_k\in\R^{(\rho_{k-1}n_{\pi_k})\times\rho_k}$ with
\begin{equation}
U_k = (U_{k-1}\otimes I_{n_{\pi_k}})\,G_k,
\label{eq:nested-basis}
\end{equation}
where the product uses this matrix reshaping. Reshape each $G_k$ into a
three-index array indexed by (left bond, mode $\pi_k$, right bond) to
obtain the $k$th TT core. At the final unfolding,
$A_d=\operatorname{vec}(X^\pi)$ is a single column, and its column space
is $\operatorname{span}(\operatorname{vec}(X^\pi))$, not generally
$\operatorname{span}(1)$. The same nesting gives a coefficient vector
$g_d\in\R^{\rho_{d-1}n_{\pi_d}}$ such that
\[
\operatorname{vec}(X^\pi)=(U_{d-1}\otimes I_{n_{\pi_d}})g_d.
\]
Reshape $g_d$ as $G_d\in\R^{\rho_{d-1}\times n_{\pi_d}\times1}$. Together
with $U_0=1$, these factorizations give the exact TT contraction
$G_1G_2\cdots G_d$ with $\rho_k=\rank(A_k)$ at every internal bond.
This is the
standard TT-SVD existence argument \cite{oseledets2011tensor} applied in the
order $\pi$, with arbitrary bases in place of singular vectors.
\end{proof}

\begin{proposition}[Exact TT cut-rank characterization]
\label{prop:cutrank}
For a fixed ordering $\pi$, the minimal exact TT-rank at position $k$
equals the cut rank of the corresponding prefix bipartition, and this
minimum is attained simultaneously at all $k$ by one exact TT:
\begin{equation}
r_k^{\pi,\min}=r(S_k),\qquad k=0,\ldots,d.
\label{eq:cut-rank}
\end{equation}
\end{proposition}
\begin{proof}
Immediate from Lemmas~\ref{lem:lower}--\ref{lem:attain}: Lemma~\ref{lem:lower}
shows every exact TT has $\rho_k\ge r(S_k)$, and Lemma~\ref{lem:attain}
exhibits one exact TT attaining $\rho_k=r(S_k)$ for all $k$ at once, so
$r(S_k)$ is simultaneously the minimum and an attained value.
\end{proof}

\subsection{Storage identity, permutation/chain bijection, and path cost}
An ordering $\pi$ induces the prefix chain
\[
\varnothing=S_0\subset S_1\subset\cdots\subset S_d=[d],
\qquad |S_k|=k,\qquad S_k=\{\pi_1,\ldots,\pi_k\}.
\]
This is a bijection between permutations $\pi\in\mathfrak S_d$ and maximal chains in
the Boolean lattice $2^{[d]}$: every maximal chain corresponds to exactly
one ordering (the mode added at each step), and every ordering produces
exactly one maximal chain. The sum in Eq.~\eqref{eq:storage} is
nondecreasing in every $\rho_k$, every exact TT has $\rho_k\ge r(S_k)$, and
Proposition~\ref{prop:cutrank} supplies one TT with equality for all $k$. The
minimum in Eq.~\eqref{eq:storage} is therefore attained at these ranks:
\begin{equation}
P_{\mathrm{exact}}(\pi)=\sum_{k=1}^{d}r(S_{k-1})\,n_{\pi_k}\,r(S_k).
\label{eq:path-cost}
\end{equation}
Define, for each subset $S$ and each mode $j\notin S$, the edge cost
\begin{equation}
c(S,j):=r(S)\,n_j\,r(S\cup\{j\}).
\label{eq:edge-cost}
\end{equation}
Then Eq.~\eqref{eq:path-cost} is exactly the total edge cost of the
maximal chain corresponding to $\pi$, so the exact mode-ordering problem
Eq.~\eqref{eq:exact-problem} is equivalent to finding a minimum-weight
maximal chain from $\varnothing$ to $[d]$ in the directed acyclic subset
graph with edges $S\to S\cup\{j\}$ weighted by $c(S,j)$.

\subsection{Bellman recurrence and global optimality}
\label{sec:dp}
Let $D(S)$ be the minimum cost of reaching $S$ from $\varnothing$ along
any path in the subset graph:
\begin{equation}
D(\varnothing)=0,\qquad
D(S)=\min_{j\in S}\bigl[D(S\setminus\{j\})+c(S\setminus\{j\},j)\bigr],
\qquad S\neq\varnothing.
\label{eq:dp}
\end{equation}

\begin{theorem}[Global exact mode-ordering optimality]
\label{thm:global}
For the exact subset ranks of Eq.~\eqref{eq:subset-rank},
\[
D([d])=\min_{\pi\in\mathfrak S_d}P_{\mathrm{exact}}(\pi),
\]
and backtracking minimizing predecessors in Eq.~\eqref{eq:dp} returns a
globally minimum-storage exact TT ordering.
\end{theorem}
\begin{proof}
By the bijection above, every permutation is a maximal chain from
$\varnothing$ to $[d]$ in the subset graph, and its total edge weight is
$P_{\mathrm{exact}}(\pi)$ by Eq.~\eqref{eq:path-cost}. Conversely, every path from
$\varnothing$ to $[d]$ that adds one previously unused mode at each step
is a maximal chain and hence corresponds to some permutation. The subset
graph is acyclic (cardinality strictly increases along every edge), so an
optimal path to $S$ decomposes into an optimal path to some predecessor
$S\setminus\{j\}$ followed by the edge $(S\setminus\{j\},j)$: the edge
weight $c(S\setminus\{j\},j)$ depends only on $S\setminus\{j\}$, $j$, and
$S$ (via $r(S\setminus\{j\})$ and $r(S)$, both fixed once the exact-rank
table is fixed), not on how $S\setminus\{j\}$ was reached. Bellman's
optimality principle therefore applies, and induction on $|S|$ proves
$D(S)=\min\{\text{path cost to } S\}$ for every $S$, in particular
$D([d])=\min_\pi P_{\mathrm{exact}}(\pi)$.
\end{proof}

The recurrence is standard acyclic shortest-path dynamic programming, and
subset versions of it are classical (Section~\ref{sec:related}). What the
theorem adds is that exact TT storage satisfies its hypotheses: the unordered
prefix is a sufficient state, and the cost is additive along the edges of the
subset graph.

\subsection{Complement symmetry and conditional complexity}
Because $r(S)=r(S^c)$, at most $2^{d-1}-1$ nontrivial cut-rank values need
be computed and cached (excluding $r(\varnothing)=r([d])=1$); every
subset's rank can be looked up via its complement if that is cheaper. The
subset graph has $2^d$ vertices and $d\,2^{d-1}$ directed edges, so the
Bellman recurrence Eq.~\eqref{eq:dp} requires $O(d\,2^d)$ edge relaxations
given the rank table. Exhaustive enumeration evaluates $d!$ orders, and
$2^d<d!$ for all $d\ge4$. The total cost depends on how the rank table is
obtained: if each $r(S)$ requires an SVD of the unfolding, the
$2^{d-1}-1$ rank evaluations dominate the recurrence.

\subsection{Searching up to half of the optimal cost}
\label{sec:half}
The full recurrence visits every subset. Reversing an order yields a smaller
search. Let $D(S)$ be as in \eqref{eq:dp}. Because $r(S)=r(S^c)$, the edge from $S$ to
$S\cup\{j\}$ costs the same as the edge from $(S\cup\{j\})^c$ to $S^c$, so the
cheapest completion of a prefix $S$ costs $D(S^c)$.

\begin{proposition}[Half-cost search]
\label{prop:half}
Let $P^\star=\min_\pi P_{\mathrm{exact}}(\pi)$ and
$\mathcal H=\{S:2D(S)\le P^\star\}$. Then
\begin{equation}
P^\star=\min\bigl\{D(S)+c(S,j)+D\bigl((S\cup\{j\})^c\bigr):
S\in\mathcal H,\ j\notin S,\ (S\cup\{j\})^c\in\mathcal H\bigr\}.
\label{eq:half}
\end{equation}
Run Dijkstra's algorithm from $\varnothing$ and, whenever a subset $S$ is settled, evaluate the sum in \eqref{eq:half} for every
$j\notin S$ for which $(S\cup\{j\})^c$ is already settled. Stopped when the smallest unsettled value is at
least half of the best sum in \eqref{eq:half} found so far, the algorithm returns
an optimal order. It expands only subsets of $\mathcal H$ and needs $r$ only on
$\mathcal H$ and its neighbors.
\end{proposition}
\begin{proof}
Every term on the right is the cost of a complete order, so it is at least
$P^\star$. Let $S_0,\dots,S_d$ be the prefixes of an optimal order. Then
$D(S_k)+D(S_k^c)=P^\star$ for all $k$, and $D(S_k)$ increases strictly from $0$ to
$P^\star$. Let $k$ be the largest index with $2D(S_k)\le P^\star$. Then
$k<d$ and $2D(S_{k+1}^c)=2P^\star-2D(S_{k+1})<P^\star$, so $S=S_k$ with the
next mode is feasible in \eqref{eq:half} and attains $P^\star$.

For the algorithm, note that edge costs are positive, so subsets are settled in order of $D$. Put $T=(S\cup\{j\})^c$. The
edge from $S$ to $S\cup\{j\}$ and the edge from $T$ to $T\cup\{j\}=S^c$ have the same cost, so the sum in
\eqref{eq:half} is the same for $(S,j)$ and $(T,j)$. It is therefore evaluated as soon as the later of $S$ and $T$ is
settled, whichever that is. Let $U$ be the best sum found so far, and suppose that $U>P^\star$ when the smallest unsettled
value is at least $U/2$. The two sets $S$ and $T$ of the optimal pair above satisfy $D\le P^\star/2<U/2$, so both are
settled and their sum $P^\star$ has been evaluated, which contradicts $U>P^\star$. Hence the algorithm stops only with $U=P^\star$.
Once $U=P^\star$, no further subset with $2D(S)\ge P^\star$ is expanded; before that, by the same argument, every expanded
subset lies in $\mathcal H$.
\end{proof}

This is bidirectional search \cite{pohl1969} in which symmetry makes the second
search redundant. The worst case is still exponential. The saving
depends on the tensor and is measured in Section~\ref{sec:tableC}.

\subsection{Hardness for implicitly given tensors}
\label{sec:hard}
Can the optimum be found in time polynomial in $d$? For a dense tensor
the question is moot: its $N\ge2^d$ entries are the input, and the full-tensor
rank computations and the recurrence together take $O(N^{5/2})$ operations. For a tensor given by a
short description the answer is negative unless $\mathrm{P}=\mathrm{NP}$.

\begin{theorem}[Hardness]
\label{thm:hard}
Computing $\min_\pi P_{\mathrm{exact}}(\pi)$ is NP-hard for tensors given by a
generator matrix of a linear code, where the tensor is the $0$--$1$ indicator of
the code. This holds with equal mode sizes $n_j=O(d)$.
\end{theorem}
\begin{proof}
Let $C\subseteq\mathbb F_q^d$ be a linear code over a fixed finite field and
$\lambda(S)=\dim C|_S+\dim C|_{S^c}-\dim C$, where $C|_S$ is the restriction to the
coordinates in $S$. The trellis width of $C$ is
$\min_\pi\max_k\lambda(S_k)$, and computing it from a generator matrix is
NP-hard \cite{kashyap2008}. Choose the smallest $t$ with $\ell=q^t>d$, so that
$\ell\le qd$, and let
$C'\subseteq\mathbb F_\ell^d$ be generated by the same matrix. The input of the ordering problem is this matrix together with
an irreducible polynomial of degree $t$ that defines $\mathbb F_\ell$ over $\mathbb F_q$; such a polynomial is found by exhaustive search in time polynomial in $d$. Dimensions of
restrictions are ranks of submatrices and do not change under field extension, so
$C'$ has the same function $\lambda$.

Let $X$ be the indicator tensor of $C'$, with all $n_j=\ell$. Two rows of
$X_{S\mid S^c}$ indexed by elements of $C'|_S$ have equal supports if their
difference extends by zero to a codeword, and disjoint supports otherwise. All other
rows vanish. Hence $r(S)$ is the number of cosets,
$\ell^{\dim C|_S-(\dim C-\dim C|_{S^c})}=\ell^{\lambda(S)}$. For an order $\pi$ put
$w=\max_k\lambda(S_k)$ and $M=\max_k(\lambda(S_{k-1})+\lambda(S_k))$. Since
$\lambda$ changes by at most one when a coordinate is added,
$M\in\{2w-1,2w\}$ if $w\ge1$ and $M=0$ if $w=0$, so $w=\lceil M/2\rceil$. By
\eqref{eq:path-cost},
\[
\ell^{M+1}\ \le\ P_{\mathrm{exact}}(\pi)=\sum_{k=1}^d\ell^{1+\lambda(S_{k-1})+\lambda(S_k)}
\ \le\ d\,\ell^{M+1}\ <\ \ell^{M+2}.
\]
The minimum storage, a number of $O(d\log d)$ bits, thus determines the smallest value of $M$ over all orders, and
$\lceil M/2\rceil$ for that value is the trellis width.
\end{proof}

We confirmed the reduction on $200$ random binary codes with $5\le d\le8$. The width computed
from the minimum storage was correct for all of them, and for the $100$ codes with $d\le6$ the rank
formula held at every cut of the indicator tensor over $\mathbb F_2$. The theorem
uses an alphabet that grows with $d$. It does not cover a fixed mode size, dense input, tensors given in TT format, or quadratic forms. For quadratic forms, minimizing the largest rank is NP-hard \cite{ramya2025}
(Section~\ref{sec:related}); we do not know whether the same holds for the storage.

\section{Computing the Cut Ranks}
\label{sec:cutranks}
The dynamic program needs the cut rank $r(S)$ of every subset $S$, but it does not depend on how these ranks
are computed. We use three methods.

\paragraph{Full tensor.} The reference method forms $X_{S\mid S^c}$ and computes
a numerical rank by SVD. For $N=\prod_jn_j$ entries and an $m\times n$
unfolding, $mn=N$, one dense SVD costs $O(N\min(m,n))$ operations.

\paragraph{Tensor-train input.} If $X$ is given as a TT, a
permutation to the order $[S,S^c]$ can be carried out by adjacent swaps, each
with a QR step and a truncated SVD of the merged pair of cores. We use the
\texttt{permute} routine of the THOR library \cite{thor2026} with tolerance $10^{-12}$ (local tolerance
$10^{-12}/d^{3/2}$) and read $r(S)$ as the TT-rank after $|S|$ modes. The result
is a numerical rank in the sense of Section~\ref{sec:vocab}.

\paragraph{Closed-form ranks.} For particular families, ranks are available
without forming the tensor. The next section gives one such family.

\section{Quadratic Forms: Closed-Form Ranks and Greedy Ordering}
\label{sec:quadratic}
\subsection{All cut ranks and singular values}
Let mode $i$ carry a grid $\Gamma_i\subset\R$ of $n_i\ge2$ distinct points with $\Gamma_i=-\Gamma_i$, and
let
\[
\mu_i=\frac1{n_i}\sum_{t\in \Gamma_i}t^2,\qquad
\nu_i=\frac1{n_i}\sum_{t\in \Gamma_i}t^4-\mu_i^2 .
\]
Here $\nu_i\ge0$ is the variance of $t^2$ on $\Gamma_i$. Let $Q\in\R^{d\times d}$ be symmetric and let $X$ hold the values of
$f(x)=x^\top Qx$ on $\Gamma_1\times\cdots\times \Gamma_d$. For $S\subseteq[d]$ define
\begin{equation}
\alpha_S^2=\sum_{i\in S}\nu_iQ_{ii}^2
+4\sum_{\substack{i<j\\ i,j\in S}}\mu_i\mu_jQ_{ij}^2,
\qquad \tau=\sum_{i=1}^d\mu_iQ_{ii},
\label{eq:alpha}
\end{equation}
$a_S=1$ if $\alpha_S\ne0$, $a_S=0$ otherwise, and
$M_S=\operatorname{diag}(\sqrt{\mu_i}:i\in S)$.

\begin{proposition}[Closed form]
\label{prop:closed}
For every nonempty proper subset $S$, the nonzero singular values of
$X_{S\mid S^c}$ are $\sqrt{n_1\cdots n_d}$ times the nonzero singular values of
\begin{equation}
\begin{pmatrix}\tau&\alpha_{S^c}\\ \alpha_S&0\end{pmatrix}
\oplus 2M_S\,Q_{S,S^c}M_{S^c}.
\label{eq:core}
\end{equation}
Consequently
\begin{equation}
r(S)=\rank(Q_{S,S^c})+a_S+a_{S^c}+\delta_S,
\label{eq:rankformula}
\end{equation}
where $\delta_S=1$ if $a_S=a_{S^c}=0$ and $\tau\neq0$, and $\delta_S=0$
otherwise.
\end{proposition}
\begin{proof}
On functions of $x_S$ use the inner product given by the mean of
$g\,h$ over $\prod_{i\in S}\Gamma_i$, and likewise for $S^c$. Set $h_S(x)=x^\top Q_{SS}x-\sum_{i\in S}\mu_iQ_{ii}$. The
functions $1$, $x_i$ ($i\in S$) and $h_S$ are mutually orthogonal: $x_i$ and
$x_ix_j$ with $i\ne j$ have mean zero, $h_S$ has mean zero by construction,
and every monomial of $x_ih_S$ has odd degree in at least one variable, so its mean
vanishes because the grids are symmetric. Moreover $\|x_i\|^2=\mu_i>0$. Writing
$h_S=\sum_iQ_{ii}(x_i^2-\mu_i)+2\sum_{i<j}Q_{ij}x_ix_j$, a sum of mutually
orthogonal terms, gives $\|h_S\|=\alpha_S$. Since
\[
f=\tau+h_S(x_S)+h_{S^c}(x_{S^c})+2x_S^\top Q_{S,S^c}x_{S^c},
\]
the coefficient matrix of $f$ in the orthonormal systems
$\{1,h_S/\alpha_S\}\cup\{x_i/\sqrt{\mu_i}\}$ on the two sides is
\eqref{eq:core}; if $\alpha_S=0$, then $h_S=0$ is omitted, which
deletes a zero row or column. Passing from means to sums contributes the factor
$\sqrt{n_1\cdots n_d}$. The $2\times2$
block has rank $2$, $1$ or $\delta_S$ according to whether two, one or none of
$\alpha_S,\alpha_{S^c}$ are nonzero, and $M_S$ and $M_{S^c}$ are invertible.
\end{proof}

The dominant term is known in related settings. Kazeev, Reichmann and Schwab
\cite{kazeev2013} show that TT-ranks of diffusion operators equal $2$ plus the rank of an
off-diagonal block of the coefficient matrix, off-diagonal blocks also enter upper bounds on the TT-ranks needed
to approximate Gaussian densities \cite{rohrbach2022}, Ramya and Shastri \cite{ramya2025} obtain the off-diagonal rank plus $2$ for the coefficient tensors of the quadratic forms in their
reduction, and Tichavsk\'y and Straka
\cite{tichavsky2025optimizing} report, from experiments, the TT-ranks of block-diagonal and tridiagonal forms in
the natural order. What we use beyond this is the exact value for
every subset, including the degenerate cases, and the singular values, which decide the
ties of the TS rule.

A mode contributes its diagonal entry to $\alpha_S$ only if $\nu_i>0$. This fails exactly for
$n_i=2$, where $x_i^2$ is constant. If all $n_i=2$, then $a_S=1$ only if $S$ contains two modes that interact, so the
bound $r(S)\le2+\rank(Q_{S,S^c})$ is strict for many cuts, in a pattern fixed
by the sparsity of $Q$. If all $n_i\ge3$, it is an equality whenever $Q_{SS}$ and
$Q_{S^cS^c}$ are nonzero. Ranks, and hence optimal orders, can therefore depend
on the grid even for a fixed $Q$. In the rest of this section all modes use the same grid
with $n$ points.

Two families are immediate. If every off-diagonal submatrix of $Q$ has
full rank and all entries are nonzero, $r(S)$ depends only on $|S|$ and every
order has the same storage. Such generic dense forms say nothing about an ordering method.
For tridiagonal forms we have the following.

\begin{proposition}[Tridiagonal forms]
\label{prop:tri}
Let $Q$ be tridiagonal with nonzero entries on its three
diagonals, let $d\ge4$, and let $\tau\ne0$ if $n=2$. The natural order is optimal, with
$P_{\mathrm{exact}}=18d-40$ for $n=2$ and
$P_{\mathrm{exact}}=n(9d-12)$ for $n\ge3$.
\end{proposition}
\begin{proof}
For $n\ge3$, $a_S=a_{S^c}=1$ and $Q_{S,S^c}\ne0$, so $r(S)\ge3$ for every
nontrivial $S$, and prefixes of the natural order attain $3$. Let $n=2$.
If $|S|=1$, then $S^c$ contains two adjacent modes because $d\ge4$; hence
$a_S=0$, $a_{S^c}=1$ and $r(S)=2$. By complement symmetry $r(S)=2$ for $|S|=d-1$ too. Let $2\le|S|\le d-2$. If $a_S=a_{S^c}=1$, then
$r(S)\ge3$. Otherwise one side, say $S$, has no two adjacent modes. Its two
smallest elements $i<j$ index linearly independent rows of $Q_{S,S^c}$: if
$i>1$, row $i$ is nonzero in column $i-1$ and row $j$ is not; if $i=1$, row
$i$ is supported in column $2$ alone while row $j$ has a nonzero entry in another
column, because $d\ge4$. So $\rank(Q_{S,S^c})\ge2$, and
$a_S+a_{S^c}+\delta_S\ge1$ because $\tau\neq0$. Again $r(S)\ge3$. The natural
order has ranks $1,2,3,\dots,3,2,1$ and attains all these bounds at once.
\end{proof}

\subsection{Two greedy rules with one criterion}
\label{sec:greedy}
We consider two rules that extend a prefix $S$ by one mode.
\begin{itemize}[leftmargin=*]
\item \emph{Local cost}: choose $j\notin S$ that minimizes the edge cost
  $c(S,j)=r(S)\,n_j\,r(S\cup\{j\})$.
\item \emph{TS rule} \cite{tichavsky2025optimizing}: choose $j$ that minimizes the next
  TT-rank $r(S\cup\{j\})$; among equal ranks choose the smallest retained
  singular value.
\end{itemize}
We call every mode that minimizes the first criterion \emph{admissible}, and a sequence of admissible choices a \emph{branch}.

\begin{proposition}
\label{prop:same}
If all mode sizes are equal, the two rules have the same admissible modes at
every prefix. In exact arithmetic every order produced by the TS rule is a
branch of the local-cost rule.
\end{proposition}
\begin{proof}
At a fixed prefix, $r(S)$ and $n_j=n$ do not depend on $j$, so $c(S,j)$ is
increasing in $r(S\cup\{j\})$ alone. A sequential TT-SVD without truncation has
the exact cut ranks as its TT-ranks.
\end{proof}

A difference in outcome between the two rules on tensors with equal mode
sizes is thus an effect of tie-breaking, not of a mismatch between
criterion and objective. A result that holds for all branches holds for both.

\subsection{Dense blocks}
\label{sec:blocks}
Let $Q=Q_1\oplus\cdots\oplus Q_B$ with $B\ge2$ symmetric blocks of sizes $m_b\ge4$, let every entry of every $Q_b$ be
nonzero, and let $(Q_b)_{I,J}$ have full rank for all nonempty disjoint $I,J\subset[m_b]$. This holds for almost every
choice of the blocks, because the entries of $(Q_b)_{I,J}$ are distinct free parameters and each condition
excludes the zero set of a nonzero polynomial. If $S$ contains $p_b$ modes of block $b$, then with $g_b(p)=\min(p,m_b-p)$ Proposition~\ref{prop:closed} gives
\begin{equation}
r(S)=\sum_{b}g_b(p_b)+a_S+a_{S^c}\qquad(\varnothing\ne S\ne[d]).
\label{eq:rhoB}
\end{equation}
For $n\ge3$, $a_S=a_{S^c}=1$. For $n=2$, $a_S=1$ exactly when some $p_b\ge2$, and $a_{S^c}=1$ exactly when some
$p_b\le m_b-2$; since $m_b\ge4$, they are never both zero. An order is \emph{contiguous} if it completes each block before it starts
the next. Put
\[
\sigma_m=\sum_{p=1}^{m}\bigl(g(p-1)+2\bigr)\bigl(g(p)+2\bigr),\quad g(p)=\min(p,m-p),
\qquad \sigma_m=\tfrac{m^3}{12}+O(m^2).
\]

\begin{theorem}[Optimal orders]
\label{thm:blocksopt}
For blocks as above, the optimal orders are exactly the contiguous ones, and
\[
P^\star=n\Bigl(\sum_{b}\sigma_{m_b}-\kappa_n\Bigr),\qquad \kappa_2=16,\quad \kappa_n=6\ (n\ge3).
\]
For $n=2$, an order whose first two modes lie in different blocks stores at least $14$ entries more than $P^\star$.
\end{theorem}
\begin{proof}
Let $R_k$ be the rank after $k$ modes. Give the edge that raises the count of block $b$ from $p-1$ to $p$ the weight
$w=(g_b(p-1)+2)(g_b(p)+2)$. The weights along any path sum to $\sum_b\sigma_{m_b}$. If $a_S=a_{S^c}=1$ at both ends of
an edge, then \eqref{eq:rhoB} gives $R_{k-1}R_k\ge w$, with equality exactly when every other block is empty or full.

Let $n\ge3$. Only the first and the last edge have an end of rank $1$. Each costs $3$ and has weight $6$. Hence
$\sum_kR_{k-1}R_k\ge\sum_b\sigma_{m_b}-6$, with equality exactly for contiguous orders.

Let $n=2$, and let $s\ge1$ be the number of modes placed before some block receives its second mode. These $s$ modes
lie in different blocks, so $R_k=k+1$ for $k\le s$, and $R_{s+1}=g(2)+(s-1)+2=s+3$. The first $s+1$ edges have
total weight $6s+12$, which exceeds their cost by
\[
e(s)=6s+12-\sum_{k=1}^{s}k(k+1)-(s+1)(s+3).
\]
Here $e(1)=8$, $e(2)=1$, and $e(s+1)-e(s)=6-(s+1)(s+2)-(2s+5)<0$, so $e(s)\le1$ for $s\ge2$. Since $r(S)=r(S^c)$, the
reversed order gives the same bound $e(s')$ for the last $s'+1$ edges. The two groups of edges are disjoint: the first
raises counts to at most $2$, the second raises them from at least $m_b-2\ge2$. On all other edges $a_S=a_{S^c}=1$
at both ends. Therefore $\sum_kR_{k-1}R_k\ge\sum_b\sigma_{m_b}-e(s)-e(s')\ge\sum_b\sigma_{m_b}-16$. Equality forces
$s=s'=1$, and it forces every other block to be empty or full on each of the remaining edges. The first two modes then lie in one
block and the last two in one block, so the same condition holds on the first two and the last two edges as well. A block that has been started
is thus completed before a mode of another block is placed, and the order is contiguous. Conversely,
contiguous orders attain the bound. If $s\ge2$ the sum is at least $\sum_b\sigma_{m_b}-9$, that is, $7n=14$ entries above
the optimum.
\end{proof}

\begin{theorem}[Two-point grid: every greedy branch fails]
\label{thm:blocks2}
Let the blocks be as above and $n=2$.
\begin{enumerate}[label=(\roman*),leftmargin=*]
\item Every greedy branch, under any tie-breaking, first places one mode of each block, and stores at least $14$
entries more than the optimum.
\item If all $B$ blocks have size $m$, every greedy branch stores more than $\frac{m B^2}{3\sigma_m}$ times the optimum.
For $m=4$ this is $B^2/27=d^2/432$. Hence greedy ordering has no constant approximation factor,
whatever the tie-breaking.
\item If $B=2$ and $m_1=m_2=m$, the best branch exceeds the optimum by exactly
$4\lfloor m^2/4\rfloor+10m-14$ entries, a relative excess of $3/m+O(1/m^2)$.
\end{enumerate}
\end{theorem}
\begin{proof}
(i) From a prefix with one mode in each of $s<B$ blocks, $s\ge1$, a mode of a new block gives rank $s+2$ and a second
mode of a block already started gives $s+3$. So the new block is always chosen, and Theorem~\ref{thm:blocksopt}
applies because $B\ge2$.

(ii) By (i) the first $B$ modes lie in different blocks. These edges cost $\sum_{k=1}^{B}k(k+1)\ge B^3/3$. For $k\ge B$ every block has at least one mode. Let
$u_k$ be the number of blocks that are not full. Each contributes at least $1$ to \eqref{eq:rhoB}, and $a_S+a_{S^c}\ge1$, so $R_k\ge u_k+1$,
also at $k=d$. The number $t=Bm-k$ of unplaced modes is at most $(m-1)u_k$, and $u_{k-1}\ge u_k$, so
\[
R_{k-1}R_k\ge\Bigl(\frac{t}{m-1}+1\Bigr)^2\ge\int_t^{t+1}\Bigl(\frac{x}{m-1}\Bigr)^2dx .
\]
Summing over $t=0,\dots,B(m-1)-1$ gives at least $B^3(m-1)/3$. The branch stores at least $nmB^3/3$ entries, and
$P^\star<nB\sigma_m$. Finally $\sigma_4=36$.

(iii) Write a prefix as $(p,q)$. Let $\beta$ be the path $(1,0),(1,1),(2,1),\dots,(m,1),(m,2),\dots,(m,m)$. It is a branch: from $(p,1)$ with
$2\le p<m$, staying in the first block gives rank at most $g(p)+4$, and moving to the second gives $g(p)+4$. Every
branch passes through $(1,1)$ by (i). We show that $\beta$ is cheapest among all paths that do, up to exchanging the blocks. For $3\le k\le2m-3$ the rank
$g(p)+g(k-p)+2$ is concave in $p$, and $p,k-p\ge1$, so its minimum is at an end of the feasible interval, which is
the value on $\beta$. At $k=2m-2$ the only smaller rank is $3$ at $(m-1,m-1)$, against $4$ on $\beta$. A path through that
state gains at most $7$ on the two edges that meet there, since
$\beta$ costs at most $5\cdot4+4\cdot2=28$ on them and the path $5\cdot3+3\cdot2=21$. But it has
$2\le p\le m-1$ at $k=m+1$, so $R_{m+1}\ge g(2)+g(m-1)+2=5$ and $R_m\ge4$, and the edge $(m,m+1)$ costs at least $20$
against $4\cdot3=12$ on $\beta$. The edges involved are disjoint for $m\ge4$.

It remains to compare $\beta$ with a contiguous order, whose ranks we write $C_k$. The ranks of $\beta$ are $2,3$, then
$g(k-1)+3$ for $3\le k\le m+1$, then $C_k$; and $C_1=2$, $C_k=g(k)+2$ for $2\le k\le m$, $C_{m+1}=3$. Put
$v_j=g(j)+3$. The difference of the two sums is
\[
(2\cdot3+3\cdot5)-2\cdot4-6+\sum_{j=2}^{m-1}\bigl[v_jv_{j+1}-(v_j-1)(v_{j+1}-1)\bigr]
=7+\sum_{j=2}^{m-1}\bigl(g(j)+g(j+1)+5\bigr)
=2\Bigl\lfloor\frac{m^2}{4}\Bigr\rfloor+5m-7,
\]
because $\sum_{j=0}^{m}g(j)=\lfloor m^2/4\rfloor$. Multiply by $n=2$ and divide by $P^\star=2(2\sigma_m-16)$.
\end{proof}

\begin{theorem}[Ties and the worst branch]
\label{thm:blocks3}
Let the blocks be as above.
\begin{enumerate}[label=(\roman*),leftmargin=*]
\item If $n\ge3$, every contiguous order is a greedy branch, but some branch is suboptimal.
\item Let $n\ge2$, let $B\ge2$ be fixed and let all blocks have size $m$. The storage $W_m$ of the worst greedy branch
satisfies $W_m/P^\star\to B^2$ as $m\to\infty$, and no order has a larger limiting ratio.
\end{enumerate}
\end{theorem}
\begin{proof}
(i) All first modes are equivalent. While one block is partly filled and the others are empty or full, staying gives
rank at most $g_b(p)+3$ and moving gives $g_b(p)+3$, so staying is admissible; when a block is full, all moves are
equivalent. These choices produce every contiguous order. For $b\neq b'$ the prefixes with two modes of $b$ and with one mode
each of $b$ and $b'$ both have rank $4$, so some branch starts with the latter. It is not contiguous, hence not optimal
by Theorem~\ref{thm:blocksopt}.

(ii) Let $h=\lfloor m/2\rfloor$. From any state with all $p_b<h$ (and, for $n=2$, all $p_b\ge1$) all moves lead to the
same rank. So some branch reaches $(h-1,\dots,h-1)$, with $R_k=k+O(1)$ on the way, and then $p_1=h$. From there
adding to block $1$ never increases the rank and any other move increases it, so the branch completes block $1$. In detail, $g(h+1)=g(h)$ if $m$ is odd and $g(h+1)=g(h)-1$ if $m$ is even, and $g$ decreases
by one at every later step, whereas a mode of a block at $h-1$ raises the rank by one. Now block $1$ is full and
all others are at $h-1$. Every available move raises one of them from $h-1$ to $h$ and leads to the same rank, so each is admissible even though the
rank grows. The branch takes one, completes that block for the same reason, and repeats this until all blocks are full. On this part
$R_k=Bm-k+O(1)$, because $m-h\le h+1$. Hence $W_m\ge n\sum_k\min(k,Bm-k)^2+O(m^2)=n\frac{B^3m^3}{12}+O(m^2)$. Every order has
$R_k\le\min(k,Bm-k)+2$, so its storage has the same upper bound. Divide by
$P^\star=n\bigl(\frac{Bm^3}{12}+O(m^2)\bigr)$.
\end{proof}

For two blocks the limiting factor is $4$. The hypothesis $m_b\ge4$ cannot be dropped in Theorem~\ref{thm:blocks2}. For $n=2$ and
two blocks of size $m$, enumeration of the states $(p,q)$, with $\delta_S$ from \eqref{eq:rankformula} included at $m=2$, shows that every branch
is optimal for $m=2$, while for $m=3$ the outcome depends on ties: branches end at $56$, the optimum, or at
$80$. The change at $d=8$ is therefore a property of the family. A computation over random seeds repeats one
deterministic outcome.

The two grids fail in different ways. On the two-point grid the $B-1$ choices after the first mode are forced, up to equivalent modes, and wrong, and no
rule for ties can repair them. On finer grids everything is decided by ties, and an unlucky sequence is asymptotically
as bad as the worst of all $d!$ orders. The optimal order itself is obvious for this family once the
blocks are known, so the family is a test of the rule and not a hard instance.
\section{Exact Ranks Versus Sequential Truncation}
\label{sec:approx}
Theorem~\ref{thm:global} concerns exact ranks, which are properties of $X$.
Sequential TT-SVD with a tolerance truncates at each cut the
remainder left by earlier truncations. Two orders that pass through the same
bipartition after different truncations need not see the same numerical rank
there, so the unordered prefix is no longer guaranteed to be a sufficient
state. This does not contradict the theorem; it marks where its hypothesis ends.

We measured how often the two notions differ. For five tensors with $d=4$ or $5$ and
binary modes, and twelve tolerances $\varepsilon$ from $0$ to $0.5$, we ran TT-SVD for all permutations and compared
each TT-rank with the numerical rank of the original unfolding, truncated at the
same $\varepsilon$. Of $9216$ comparisons, $9197$ agreed and the largest difference was one.
All $19$ disagreements occurred at the coarsest tolerance, $\varepsilon=0.5$,
where they are $2.5\%$ of the $768$ comparisons. For two of
the tensors the rank at some bipartition then depended on the path by which it was
reached; in a third, which accounts for $12$ of the disagreements, it did not. The sample is
too small to support a general statement about approximate ordering.

\section{Related Work}
\label{sec:related}
\paragraph{Greedy mode ordering.} Tichavsk\'y and Straka
\cite{tichavsky2025optimizing} choose the order one mode at a time during
TT-SVD (their Algorithm~3) or a cross-approximation variant (Algorithm~4).
Section~\ref{sec:numerics} compares their rule with certified optima. Li, Candan and
Sapino \cite{li2022gtt} guide the order by data characteristics.

\paragraph{Site ordering in physics and chemistry.} The analogous problem for
matrix product states has long been treated in the density-matrix
renormalization group literature, with orbital orderings based on
entanglement measures \cite{legeza2003entropy}, genetic search
\cite{moritz2005ordering}, and the inversion symmetry of singular values
\cite{dupuy2021inversion}. Watanabe, Hikihara and Ueda \cite{watanabe2025site} search all
rearrangements within a small window of sites and reuse
entanglement values stored per subset; the window moves along the chain, so
the result is locally but not globally optimal. Chen, Lu and
Zhang \cite{chen2024recovery} recover a hidden one-dimensional order under
model assumptions. Florido-Llin\`as et al.~\cite{florido2024} characterize translation-invariant and generic matrix product states
that stay compressible under every order and find them to be close to trivial, so for structured tensors the
order generally matters. Kinjo et al.~\cite{kinjo2025} rank the orders of tensor-train cores by a heuristic score built
from interaction strengths. The ordering methods above target approximation quality or
entanglement and do not certify minimum storage.

\paragraph{Structure search.} Methods that learn a tensor-network topology or a
mode permutation \cite{hashemizadeh2020adaptive,hikihara2023automatic,zheng2024svdinstn,li2022permutation}
use local, sampled or regularized search over larger design spaces.
The hierarchical search of Guo et al.~\cite{guo2026hierarchical} looks for index reshapings and tree
structures that reduce storage at a prescribed error by optimizing randomly sampled subnetworks; it is a heuristic
without a proof of optimality, whereas we compute a provably optimal order for an exact TT.

\paragraph{Exact subset algorithms.} The dynamic program we use is not new as a
technique. Held and Karp \cite{heldkarp1962} introduced it for sequencing problems.
Friedman and Supowit \cite{friedman1990} apply it to variable ordering of binary
decision diagrams, where the size of a level depends only on the set of
variables above it, the counterpart of the statement that a
cut rank depends only on the prefix set. Bodlaender et
al.~\cite{bodlaender2012} show that any vertex-ordering problem whose
cost is a sum or a maximum of terms $f(S,v)$, with $S$ the unordered set of
predecessors, is solved in $O^*(2^{|V|})$ time for a graph with vertex set $V$. Kaya and Robert
\cite{kaya2019computing} use exact subset search for dimension trees that
minimize the operation count of tensor decompositions, and Ballani and Grasedyck
\cite{ballani2014tree} build dimension trees agglomeratively from
matricization ranks. What we add is the identification of exact TT storage as
an objective of this type and its use to certify and analyze mode
orders. We are not aware of an earlier exact algorithm for this objective.

\paragraph{Order finding for algebraic branching programs.} The closest theoretical results concern read-once oblivious algebraic branching
programs (ROABPs). By a theorem of Nisan, the smallest width of each layer for a given variable order is the rank of the coefficient matrix that separates the
variables read so far from the rest (see \cite{bhargava2024}), so these widths are the TT-ranks of the coefficient tensor. Bhargava et al.~\cite{bhargava2024}
show that finding an order of least width, that is, of least maximum rank, is NP-hard even for polynomials of constant degree given by their coefficients, and give an algorithm
that searches over subsets of variables, with randomized rank tests, in $2^{O(d)}$ time for $d$ variables, up to factors polynomial in the degree and the width. They also note that their reduction excludes, under a complexity assumption, a
polynomial-time approximation scheme for the total size, which is the sum of the ranks. Ramya and Shastri \cite{ramya2025} prove that order finding is
NP-hard already for quadratic forms, and that approximating the width within any constant factor is NP-hard for polynomials given by circuits. Zhu, Ren and Liu \cite{zhu2026} study the cost of representing or simulating a polynomial by a sum of branching
programs, each with its own variable order; their total width adds up the largest widths of the summands. That measures what several orders together
can achieve and does not select one order for a single tensor train. Our objective is
different from all of these: it is the sum of $r_{k-1}n_{\pi_k}r_k$, not a maximum or a sum of ranks, and an order of least maximum rank need not have the least storage. We add
certified optima for this objective, the half-cost search, and the analysis of greedy ordering.
The reduction in Theorem~\ref{thm:hard} rests on Kashyap's theorem on trellis width \cite{kashyap2008}.

\section{Numerical Experiments}
\label{sec:numerics}
In tables, $P$ abbreviates $P_{\mathrm{exact}}$ and $P^\star$ its minimum over all
orders. Overhead always means $(P-P^\star)/P^\star$.

\paragraph{What is certified.} The dynamic program and the half-cost search certify the minimum for the rank table they are given
(Section~\ref{sec:vocab}). How far this carries over to the tensor depends on the table. For the quadratic forms with Gaussian $Q$, in
Tables~\ref{tab:main}--\ref{tab:repair} and~\ref{tab:half}, ranks follow from \eqref{eq:rankformula}, where $\rank(Q_{S,S^c})$ is a numerical rank: singular values
above $10^{-10}\max_{ij}|Q_{ij}|$ are counted. In Table~\ref{tab:main} the values of $P^\star$ for tridiagonal forms and for two blocks with $d\ge8$ equal
those of Proposition~\ref{prop:tri} and Theorem~\ref{thm:blocksopt}, which hold for generic $Q$ without reference to a tolerance. In
Tables~\ref{tab:patterns}, \ref{tab:mixed}, \ref{tab:repair} and~\ref{tab:half} no such formula covers most rows, and $P^\star$ is the certified minimum for the numerical
ranks. The optima of the published models in Table~\ref{tab:real} are confirmed in exact arithmetic (Section~\ref{sec:real}). The TS rule on quadratic
forms uses the singular values of \eqref{eq:core}: those above $10^{-9}$ times the largest count toward the rank, and two smallest retained
singular values are treated as tied if they agree to a relative $10^{-10}$.

\subsection{Validation of the implementation}
\label{sec:validation}
For five tensors with $d=4,5$ (random, heterogeneous, scrambled and structured TTs)
the dynamic program returned the brute-force minimum over all permutations.
The ranks computed from TT input agreed with those from the full tensor for all $164$ subsets
tested for six TTs with $d=4,5,6$; up to complements these are $82$ distinct
bipartitions. Runs with TT input for $d=4,\dots,10$ confirmed the
count of $2^{d-1}-1$ rank evaluations and showed that these evaluations, not the
recurrence, dominate the run time.

We checked Proposition~\ref{prop:closed} against explicit unfoldings for
generic, tridiagonal, two-block and random sparse $Q$ with nonzero integer
entries of magnitude up to $999$, on grids with $n=2$ ($d=6,8,10$), $n=3$ ($d=5$) and
$n=9$ ($d=4$). All bipartitions of $96$ tensors were tested. The formula
matched the rank of every integer unfolding modulo a $31$-bit prime and its
numerical rank, and all singular values agreed to a relative error below $10^{-15}$.
For unequal mode sizes drawn from $\{2,3,4\}$ we tested all $1240$ bipartitions of $40$ further
tensors with $d=6$ and Gaussian $Q$, again without a rank mismatch and with singular-value errors below $10^{-15}$.
At $d=20$ the ranks computed from \eqref{eq:rankformula} in floating
point and modulo the prime coincided on all $2^{20}$ subsets for each of
the four instances of Table~\ref{tab:main}. A recurrence on the numbers of placed modes per block reproduced the
closed formula of Theorem~\ref{thm:blocksopt} for $B=2$ to $16$ blocks of sizes $4$ to $30$ (19 combinations on each
grid). Finally, a separate MATLAB sweep on the two-point grid that computed all ranks from explicit
unfoldings (generic, tridiagonal and two-block forms, $d=4,6,\dots,12$, $40$
random draws each) returned the same optimal counts.

\subsection{Greedy ordering of structured quadratic forms}
\label{sec:figureB}
Table~\ref{tab:main} compares greedy ordering with the certified optimum for two-block
and tridiagonal forms, on the two-point grid $\{-1,1\}$ and on the nine-point
grid $\{-2,-1.5,\dots,2\}$ of \cite{tichavsky2025optimizing}. Since the
cut ranks do not vary between generic draws of $Q$ (we verified equality of the
whole rank table for ten Gaussian draws per family, grid and $d\le12$), more
random seeds add no information for a fixed labeling. What does vary is the
labeling, which decides ties by index, and the singular values, which decide ties
in the TS rule. We therefore report three things: the exact range over
\emph{all} branches, computed by a dynamic program restricted to
admissible edges; the local-cost rule with ties resolved by the lowest label,
under $1000$ random relabelings; and the TS rule evaluated on the
exact cuts, for Gaussian $Q$ and random labels ($200$ draws for $d\le12$,
$1000$ for $d=20$).

\begin{table}[htb]
\centering
\setlength{\belowcaptionskip}{6pt}
\caption{Greedy ordering against the certified optimum $P^\star$. ``All
branches'' is the exact range of overheads over every sequence of tied choices, and
contains both rules. ``Opt.'' is the percentage of runs that reach $P^\star$
and ``med.'' the median overhead, both under random mode labels.}
\label{tab:main}
\begin{tabular}{rrrrrrrr}
\toprule
 & & & All branches & \multicolumn{2}{c}{Lowest-label ties} & \multicolumn{2}{c}{TS rule}\\
\cmidrule(lr){5-6}\cmidrule(lr){7-8}
$n$ & $d$ & $P^\star$ & overhead (\%) & opt.\ (\%) & med.\ (\%) & opt.\ (\%) & med.\ (\%)\\
\midrule
\multicolumn{8}{l}{\emph{Two dense blocks}}\\
2 & 6 & 56 & 0.0--42.9 & 40.6 & 42.9 & 100.0 & 0.0\\
2 & 8 & 112 & 37.5 & 0.0 & 37.5 & 0.0 & 37.5\\
2 & 12 & 272 & 30.1--74.3 & 0.0 & 30.1 & 0.0 & 30.1\\
2 & 20 & 848 & 21.9--121.0 & 0.0 & 83.3 & 0.0 & 50.2\\
9 & 6 & 324 & 0.0 & 100.0 & 0.0 & 100.0 & 0.0\\
9 & 8 & 594 & 0.0--42.4 & 42.4 & 42.4 & 46.5 & 42.4\\
9 & 12 & 1314 & 0.0--74.0 & 18.2 & 32.9 & 6.5 & 32.9\\
9 & 20 & 3906 & 0.0--119.8 & 3.2 & 82.9 & 0.0 & 50.7\\
\midrule
\multicolumn{8}{l}{\emph{Tridiagonal}}\\
2 & 6 & 68 & 0.0--17.6 & 30.8 & 17.6 & 93.0 & 0.0\\
2 & 8 & 104 & 0.0--69.2 & 15.2 & 38.5 & 83.0 & 0.0\\
2 & 12 & 176 & 0.0--190.9 & 7.5 & 84.1 & 64.5 & 0.0\\
2 & 20 & 320 & 0.0--515.0 & 1.5 & 175.9 & 48.3 & 3.8\\
9 & 6 & 378 & 0.0--31.0 & 65.8 & 0.0 & 72.0 & 0.0\\
9 & 8 & 540 & 0.0--58.3 & 50.2 & 0.0 & 54.0 & 0.0\\
9 & 12 & 864 & 0.0--125.0 & 34.9 & 28.1 & 36.5 & 20.8\\
9 & 20 & 1512 & 0.0--298.2 & 21.2 & 49.4 & 23.3 & 45.5\\
\bottomrule
\end{tabular}
\end{table}

\begin{figure}[htb]
\centering
\includegraphics[width=\textwidth]{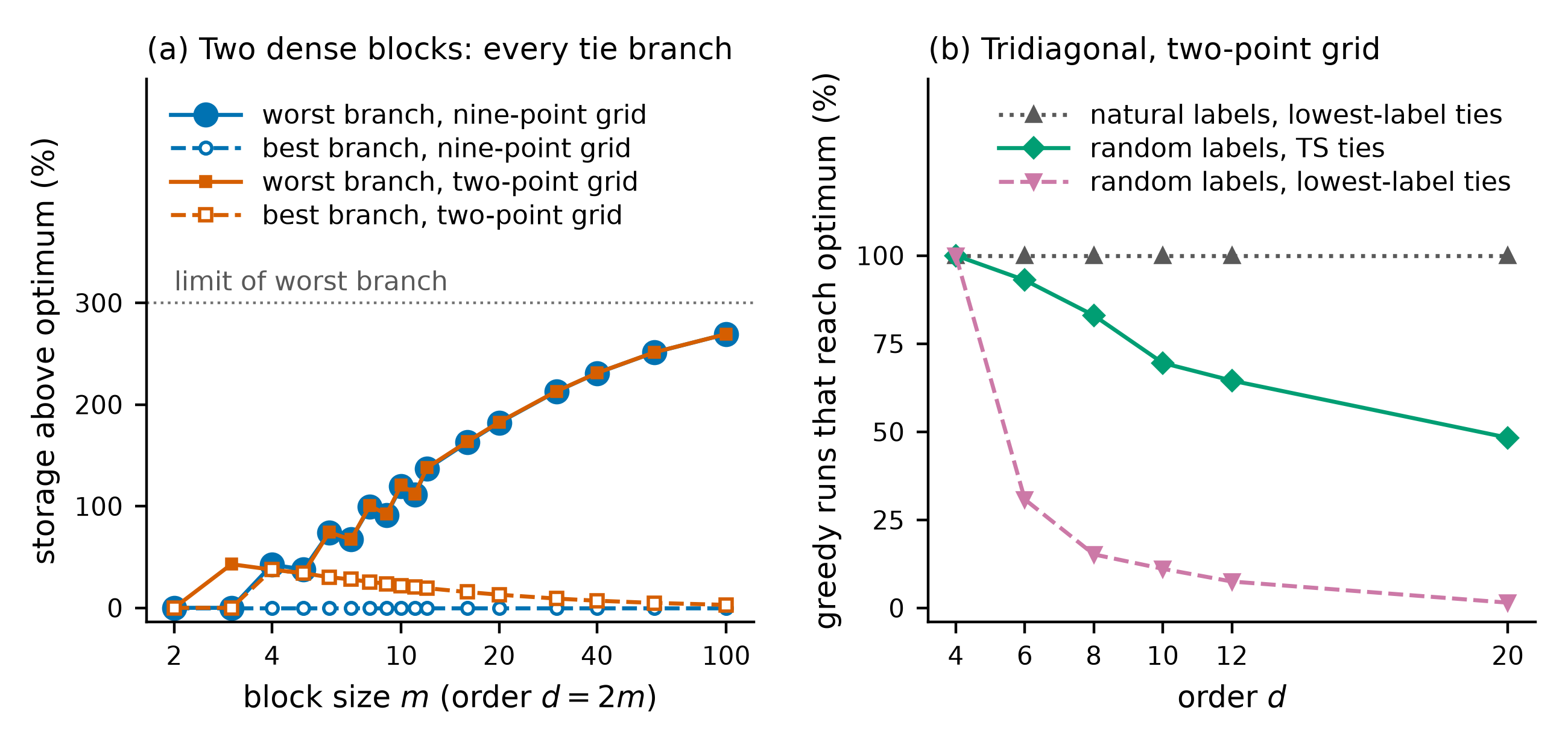}
\caption{(a) Overhead of the best and the worst greedy branch for two dense
blocks, from the recurrence on states $(p,q)$. The worst branches on the two
grids nearly coincide and approach the limit $300\%$ of
Theorem~\ref{thm:blocks3}. (b) Tridiagonal forms on the two-point grid:
percentage of runs that reach the optimum with ties resolved by lowest
label ($1000$ labelings) or by smallest retained singular value (TS rule, $200$ draws
for $d\le12$, $1000$ for $d=20$). The natural labels follow the chain.}
\label{fig:greedy}
\end{figure}

\paragraph{Two blocks.} On the two-point grid no run reaches the optimum for
$d\ge8$, as Theorem~\ref{thm:blocks2} requires. The absolute gap of the best
branch, $4\lfloor m^2/4\rfloor+10m-14$, grows with $d=2m$, but its relative overhead falls from $37.5\%$ at $d=8$ to
$21.9\%$ at $d=20$ and $2.9\%$ at $d=200$; the worst branch moves the other way
(Figure~\ref{fig:greedy}a). On the nine-point grid optimal branches exist at every
$d$, but random ties seldom find them as $d$ grows: at $d=20$ the lowest-label
rule succeeds in $3.2\%$ of labelings and the TS rule in none of
$1000$ draws, with a smallest observed overhead of $23.0\%$.

\paragraph{More blocks.} The two-block case understates the problem. For $B$ blocks of size $4$ on the two-point grid all
greedy branches have the same storage, and its ratio to the optimum is $1.38$, $2.35$, $5.20$ and $14.4$ for $B=2,4,8,16$. On the
nine-point grid some branch is always optimal and the worst branch has ratios $1.42$, $2.45$, $5.37$ and $14.8$.

\paragraph{Tridiagonal forms.} With natural labels the lowest-label rule
follows the chain and is optimal in every case. This reflects the
labels and not the method. Under random labels its success rate falls
to $1.5\%$ at $d=20$ on the two-point grid (Figure~\ref{fig:greedy}b), and the worst branch stores
more than six times the optimum. Singular values help on the two-point grid, where the TS
rule reaches the optimum in $48\%$ of the runs with a median overhead of $3.8\%$. On
the nine-point grid the two tie rules perform alike.

\paragraph{Comparison with published results.} Tichavsk\'y and Straka
\cite{tichavsky2025optimizing} ran their Algorithm~4 on randomly permuted forms
with $d=20$ and the nine-point grid, $1000$ trials per family. For two blocks they
report a mean of $5673.9$ parameters, a minimum of $3906$ and the best order in
$2$ of $1000$ trials; for tridiagonal forms a mean of $2397.8$, a minimum of
$1512$ and the best order in $25\%$ of trials. Our exact-cut version of the rule
gives means of $5770.6$ and $2287.6$ and success rates of $0\%$ and $23.3\%$. The two
procedures differ, since theirs works from sampled entries, so we expect
similar and not identical figures. Their tables of the largest TT-rank per trial allow a finer comparison (Table~\ref{tab:ts}). The
distributions have the same shape. Ours is shifted slightly toward larger ranks, and none of our $4000$ runs on two blocks found the
optimal rank $7$. By Theorem~\ref{thm:blocksopt} and Proposition~\ref{prop:tri}, and in agreement with the dynamic program, their smallest
counts, $3906$ and $1512$, are the global minima for generic forms, which their method could not establish.

\begin{table}[htb]
\centering
\setlength{\belowcaptionskip}{6pt}
\caption{Largest TT-rank of the resulting order, in percent of runs, $d=20$, nine-point grid. Published: Algorithm~4 of \cite{tichavsky2025optimizing},
$1000$ trials. Ours: TS rule on exact cuts, $4000$ draws.}
\label{tab:ts}
\begin{tabular}{llrrrrrrrr}
\toprule
largest TT-rank & & 3 & 4 & 5 & 6 & 7 & 8 & 9 & 10\\
\midrule
two blocks & published & 0 & 0 & 0 & 0 & 0.2 & 22.3 & 74.9 & 2.6\\
 & ours & 0 & 0 & 0 & 0 & 0 & 16.9 & 78.9 & 4.2\\
tridiagonal & published & 25.8 & 36.0 & 27.4 & 9.2 & 1.6 & 0 & 0 & 0\\
 & ours & 23.6 & 34.6 & 28.5 & 11.4 & 1.9 & 0.05 & 0 & 0\\
\bottomrule
\end{tabular}
\end{table}

\subsection{Other interaction patterns and unequal mode sizes}
\label{sec:patterns}
Blocks and chains are special. Table~\ref{tab:patterns} covers ten
sparsity patterns of $Q$ at $d=16$, with $20$ Gaussian draws per pattern and grid and $10$ random labelings per
draw: a path, a cycle, a pentadiagonal band, a star, a binary tree, a $4\times4$ lattice, three block structures and
random connected graphs with $23$ edges. The diagonal of $Q$ is always nonzero. The TS rule has no ties after the singular values are
compared, except between equivalent modes, so its percentages rest on the $20$ draws and are coarse.

\begin{table}[htb]
\centering
\setlength{\belowcaptionskip}{6pt}
\caption{Greedy ordering for ten interaction patterns, $d=16$. Columns as in Table~\ref{tab:main}. For
the range over all branches, the lower end is the largest best-branch overhead and the upper end the largest worst-branch
overhead over the draws. For random graphs $P^\star$ is the range over the draws.}
\label{tab:patterns}
\setlength{\tabcolsep}{5pt}
\begin{tabular}{rlrrrrrr}
\toprule
 & & & All branches & \multicolumn{2}{c}{Lowest-label ties} & \multicolumn{2}{c}{TS rule}\\
\cmidrule(lr){5-6}\cmidrule(lr){7-8}
$n$ & pattern & $P^\star$ & overhead (\%) & opt.\ (\%) & med.\ (\%) & opt.\ (\%) & med.\ (\%)\\
\midrule
2 & path & 248 & 0.0--338.7 & 3.5 & 142.7 & 65.0 & 0.0\\
2 & cycle & 400 & 0.0--172.0 & 4.5 & 76.5 & 50.0 & 2.0\\
2 & band & 400 & 0.0--206.5 & 0.0 & 97.5 & 0.0 & 103.2\\
2 & star & 120 & 0.0 & 100.0 & 0.0 & 100.0 & 0.0\\
2 & binary tree & 276 & 0.0--218.1 & 0.5 & 44.9 & 5.0 & 16.7\\
2 & $4\times4$ lattice & 624 & 0.0--79.5 & 0.0 & 46.5 & 5.0 & 10.6\\
2 & blocks $8+8$ & 512 & 25.4--100.4 & 0.0 & 59.8 & 0.0 & 59.8\\
2 & blocks $4+12$ & 704 & 6.0--60.5 & 0.0 & 35.5 & 0.0 & 6.0\\
2 & blocks $4+4+4+4$ & 256 & 135.2 & 0.0 & 135.2 & 0.0 & 135.2\\
2 & random graph & 386--570 & 0.0--173.1 & 0.0 & 51.6 & 5.0 & 22.4\\
\midrule
9 & path & 1188 & 0.0--201.5 & 29.0 & 41.7 & 25.0 & 41.7\\
9 & cycle & 1998 & 0.0--125.2 & 28.0 & 27.9 & 30.0 & 22.1\\
9 & band & 1998 & 0.0--192.8 & 8.0 & 57.2 & 10.0 & 38.3\\
9 & star & 1188 & 0.0 & 100.0 & 0.0 & 100.0 & 0.0\\
9 & binary tree & 1422 & 0.0--81.0 & 1.0 & 18.4 & 5.0 & 13.3\\
9 & $4\times4$ lattice & 3006 & 0.0--89.2 & 0.5 & 38.8 & 0.0 & 27.2\\
9 & blocks $8+8$ & 2394 & 0.0--99.2 & 8.5 & 60.2 & 0.0 & 60.2\\
9 & blocks $4+12$ & 3258 & 0.0--60.8 & 18.0 & 29.8 & 5.0 & 7.7\\
9 & blocks $4+4+4+4$ & 1242 & 0.0--144.9 & 1.5 & 66.7 & 25.0 & 66.7\\
9 & random graph & 1944--2700 & 0.0--162.5 & 1.5 & 37.6 & 5.0 & 22.3\\
\bottomrule
\end{tabular}
\end{table}

Two observations hold across the table. Except for blocks on the two-point grid, every instance has an
optimal branch, so with equal mode sizes the loss of greedy ordering comes from ties. Yet these ties are rarely resolved well: apart from
the star, where every branch is optimal, neither rule finds the optimum in more than $65\%$ of the runs of any pattern, and median
overheads between $20\%$ and $100\%$ are common.

With unequal mode sizes the two rules have different criteria, because the edge cost contains $n_j$ and the TS rule ignores
it. We drew each $n_j$ from $\{2,3,5,9\}$, with equispaced points on $[-1,1]$ for $n_j\le5$ and the nine-point grid above for $n_j=9$, for $40$ draws and five
labelings per pattern (Table~\ref{tab:mixed}). For most instances no branch of either rule is optimal. The
local-cost rule, which minimizes the exact storage increment, is worse than the TS rule on every
pattern. One likely reason, which we did not test, is that it favors small modes regardless of the couplings they cut. Charging the true cost
of the next step is thus no improvement over the TS criterion.

\begin{table}[htb]
\centering
\setlength{\belowcaptionskip}{6pt}
\caption{Unequal mode sizes $n_j\in\{2,3,5,9\}$, $d=16$, $40$ draws with five labelings each. ``No branch'' is the percentage of draws for
which no tie-breaking of the rule reaches $P^\star$.}
\label{tab:mixed}
\begin{tabular}{lrrrrrr}
\toprule
 & \multicolumn{3}{c}{TS rule} & \multicolumn{3}{c}{Local cost, lowest-label ties}\\
\cmidrule(lr){2-4}\cmidrule(lr){5-7}
pattern & no branch (\%) & opt.\ (\%) & med.\ (\%) & no branch (\%) & opt.\ (\%) & med.\ (\%)\\
\midrule
path & 87.5 & 5.0 & 53.6 & 100.0 & 0.0 & 218.1\\
$4\times4$ lattice & 100.0 & 0.0 & 63.4 & 100.0 & 0.0 & 78.5\\
binary tree & 87.5 & 0.0 & 36.0 & 100.0 & 0.0 & 137.8\\
blocks $8+8$ & 100.0 & 0.0 & 110.7 & 100.0 & 0.0 & 169.0\\
random graph & 100.0 & 0.0 & 44.0 & 100.0 & 0.0 & 96.1\\
\bottomrule
\end{tabular}
\end{table}

\subsection{How much of the loss can be repaired cheaply}
\label{sec:repair}
A reference optimum lets us test inexpensive remedies. The first is a \emph{beam search} that keeps the $w$ cheapest prefixes of each
size, measured by $D$, with random ties; $w=1$ is the local-cost rule. A beam extension of the TS rule is available in a public repository \cite{ttmodeopt}. The second is an \emph{insertion descent}: starting from
some order, move the single mode whose reinsertion elsewhere lowers the storage most, until no move helps. Table~\ref{tab:repair} uses the
setting of Tables~\ref{tab:patterns} and~\ref{tab:mixed} with $20$ new draws per row. For equal mode sizes only the random graphs have ranks that differ between draws; in the other rows the variation comes
from labels, starts and ties.

\begin{table}[p]
\centering
\setlength{\belowcaptionskip}{6pt}
\caption{Remedies for greedy ordering, $d=16$. Entries give the percentage of runs that reach $P^\star$ and the largest overhead.
Beam: $w=16$, $100$ runs. Descent from the lowest-label greedy order and best of ten descents from random orders: $200$ runs each. The last
row is the mean percentage of all $2^{15}-1$ ranks that a run evaluates, averaged over the rows above.}
\label{tab:repair}
\begin{tabular}{rlrrrrrr}
\toprule
 & & \multicolumn{2}{c}{Beam, $w=16$} & \multicolumn{2}{c}{Descent from greedy} & \multicolumn{2}{c}{Best of 10 descents}\\
\cmidrule(lr){3-4}\cmidrule(lr){5-6}\cmidrule(lr){7-8}
$n$ & pattern & opt.\ (\%) & max.\ (\%) & opt.\ (\%) & max.\ (\%) & opt.\ (\%) & max.\ (\%)\\
\midrule
2 & path & 45.0 & 75.0 & 97.5 & 61.3 & 100.0 & 0.0\\
2 & cycle & 18.0 & 54.0 & 100.0 & 0.0 & 100.0 & 0.0\\
2 & band & 10.0 & 82.0 & 48.5 & 6.0 & 98.5 & 3.0\\
2 & star & 100.0 & 0.0 & 100.0 & 0.0 & 100.0 & 0.0\\
2 & binary tree & 55.0 & 15.9 & 8.0 & 92.8 & 56.0 & 6.5\\
2 & $4\times4$ lattice & 12.0 & 30.4 & 25.0 & 53.8 & 99.5 & 7.1\\
2 & blocks $8+8$ & 0.0 & 59.8 & 100.0 & 0.0 & 100.0 & 0.0\\
2 & blocks $4+12$ & 0.0 & 6.0 & 100.0 & 0.0 & 100.0 & 0.0\\
2 & blocks $4+4+4+4$ & 0.0 & 135.2 & 100.0 & 0.0 & 100.0 & 0.0\\
2 & random graph & 46.0 & 29.8 & 17.0 & 63.7 & 76.0 & 9.6\\
\midrule
9 & path & 100.0 & 0.0 & 100.0 & 0.0 & 100.0 & 0.0\\
9 & cycle & 98.0 & 11.7 & 100.0 & 0.0 & 100.0 & 0.0\\
9 & band & 76.0 & 36.0 & 100.0 & 0.0 & 100.0 & 0.0\\
9 & star & 100.0 & 0.0 & 100.0 & 0.0 & 100.0 & 0.0\\
9 & binary tree & 100.0 & 0.0 & 20.5 & 53.8 & 77.0 & 9.5\\
9 & $4\times4$ lattice & 78.0 & 16.2 & 13.0 & 46.4 & 88.0 & 5.4\\
9 & blocks $8+8$ & 64.0 & 60.2 & 100.0 & 0.0 & 100.0 & 0.0\\
9 & blocks $4+12$ & 59.0 & 29.8 & 100.0 & 0.0 & 100.0 & 0.0\\
9 & blocks $4+4+4+4$ & 96.0 & 20.3 & 100.0 & 0.0 & 100.0 & 0.0\\
9 & random graph & 70.0 & 16.5 & 14.5 & 51.4 & 75.0 & 8.7\\
\midrule
2--9 & path & 5.0 & 127.7 & 61.5 & 56.4 & 99.5 & 8.9\\
2--9 & $4\times4$ lattice & 0.0 & 89.6 & 29.0 & 33.5 & 88.0 & 3.9\\
2--9 & binary tree & 0.0 & 109.6 & 15.5 & 49.9 & 74.0 & 11.6\\
2--9 & blocks $8+8$ & 0.0 & 139.3 & 79.0 & 2.6 & 100.0 & 0.0\\
2--9 & random graph & 0.0 & 95.4 & 9.5 & 33.5 & 66.5 & 7.5\\
\midrule
\multicolumn{2}{l}{ranks evaluated (\%)} & \multicolumn{2}{c}{4.1} & \multicolumn{2}{c}{1.5} & \multicolumn{2}{c}{14.0}\\
\bottomrule
\end{tabular}
\end{table}

The remedies fail in different places. On the two-point grid a beam of $16$ never reaches the optimum for blocks, and for four blocks even
$w=256$ leaves the full greedy overhead of $135.2\%$, because all cheap short prefixes start several blocks at once. Insertion descent solves
every block instance with equal mode sizes from every start we tried, but from the greedy order it often stops early on trees, lattices and random graphs. Ten
random starts are the most reliable choice in the table: the optimum is found in at least half of the runs for every row, and the largest
overhead is $11.6$\%. A separate smaller set of 20 runs per row reached $15.9$\%, on the binary tree with $n=2$, so rare larger values should be expected. Averaged over the rows, it reaches the optimum in 92\% of runs. It costs about a seventh of all ranks at $d=16$. One sweep of insertions
examines at most $d^3$ cuts, so this share should fall as $d$ grows if the number of sweeps stays moderate; we did not measure it for larger $d$. None of these remedies comes with a certificate; that still requires the exact method.

\begin{figure}[htb]
\centering
\includegraphics[width=\textwidth]{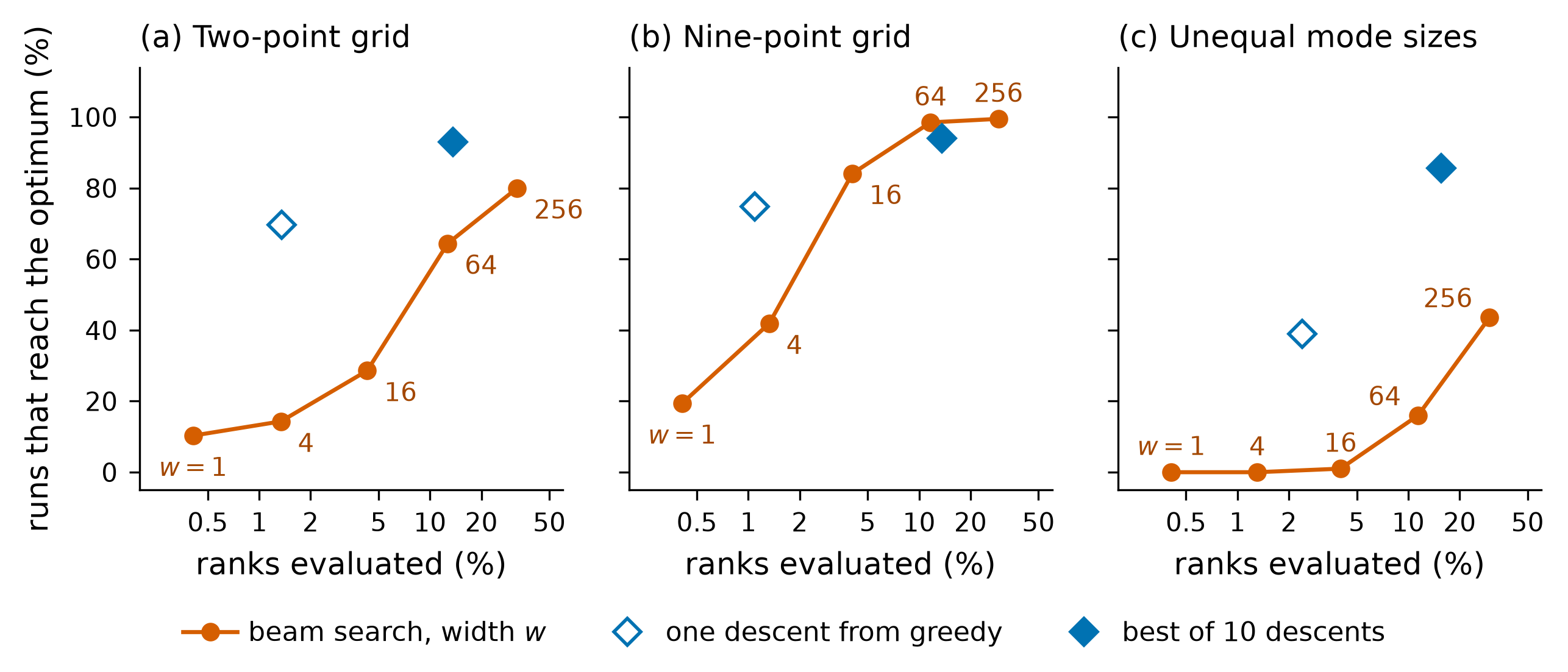}
\caption{Success rate of the remedies against the share of the $2^{15}-1$ ranks they evaluate, $d=16$, in the setting of Table~\ref{tab:repair}.
Each point is a mean over the interaction patterns: ten in (a) and (b), five in (c). Numbers give the beam width $w$; $w=1$ is the local-cost rule with random ties.}
\label{fig:remedies}
\end{figure}

Figure~\ref{fig:remedies} compares the remedies by the share of ranks they evaluate. On the nine-point grid a beam of $w=64$ reaches the optimum
more often than ten descents, with slightly fewer ranks. On the two-point grid and for unequal mode sizes ten descents do better than a beam of
$w=256$, which evaluates about twice as many ranks.

\subsection{Published models}
\label{sec:real}
The tensors so far are synthetic. We also ran the methods on nine published models (Table~\ref{tab:real}).

\emph{Power grids.} With the DC approximation, the function $\frac12\theta^\top K\theta$ has the nodal power injections of a
grid as its gradient, where $\theta$ holds the bus voltage angles and $K$ is the susceptance matrix with weights $1/(x_{ij}\gamma_{ij})$ for the line reactances
$x_{ij}$ and transformer tap ratios $\gamma_{ij}$ ($1$ for a plain line). We took both from the IEEE and MATPOWER \cite{zimmerman2011} test cases with $9$, $14$, $24$ and $30$ buses, fixed the angle of the slack bus at
zero, and sampled the function on the nine-point grid, which gives $d=8,13,23,29$. Ranks follow from Proposition~\ref{prop:closed}.

\emph{Bayesian networks.} Here $X$ is the joint probability table of a published network, with one mode per variable. We took
\textsc{asia} \cite{lauritzen1988}, \textsc{sachs} \cite{sachs2005}, whose structure and probabilities describe
protein signaling, and the small networks \textsc{cancer}, \textsc{earthquake} and \textsc{survey} from the \textsc{bnlearn} repository
\cite{scutari2010}. These tensors are not quadratic forms. We formed them from the printed probabilities as exact fractions and
computed all ranks modulo the prime $2\,147\,483\,629$, so no numerical tolerance enters the ranks. The TS rule compares the smallest retained singular values from a
floating-point SVD, taken at the index given by the modular rank, with relative tolerance $10^{-10}$.

\begin{table}[htb]
\centering
\setlength{\belowcaptionskip}{6pt}
\setlength{\tabcolsep}{4.5pt}
\caption{Published models. ``Listed'' is the overhead of the order in which the source lists the modes, ``random'' the median overhead of
$200$ random orders. ``Best of 10'' is the best of ten insertion descents from random orders ($200$ runs). The TS rule was run under $50$ random
labelings and gave the same storage each time. All overheads are in percent.}
\label{tab:real}
\begin{tabular}{lrrrrrrrrr}
\toprule
 & & & & & \multicolumn{2}{c}{Lowest-label ties} & TS rule & \multicolumn{2}{c}{Best of 10}\\
\cmidrule(lr){6-7}\cmidrule(lr){9-10}
model & $d$ & $P^\star$ & listed & random & opt.\ (\%) & med. & overhead & opt.\ (\%) & max.\\
\midrule
9-bus grid & 8 & 720 & 50.0 & 38.7 & 15.0 & 8.7 & 8.7 & 99.0 & 8.7\\
14-bus grid & 13 & 1647 & 3.8 & 91.0 & 2.0 & 24.0 & 15.3 & 84.0 & 4.9\\
24-bus grid & 23 & 3654 & 52.5 & 232.9 & 0.0 & 62.2 & 17.5 & 34.5 & 14.5\\
30-bus grid & 29 & 4986 & 17.0 & 298.9 & 0.0 & 58.6 & 10.5 & 7.5 & 16.8\\
\midrule
\textsc{cancer} & 5 & 32 & 0.0 & 50.0 & 100.0 & 0.0 & 0.0 & 100.0 & 0.0\\
\textsc{earthquake} & 5 & 32 & 0.0 & 50.0 & 100.0 & 0.0 & 0.0 & 100.0 & 0.0\\
\textsc{survey} & 6 & 68 & 14.7 & 213.2 & 29.5 & 47.1 & 0.0 & 100.0 & 0.0\\
\textsc{asia} & 8 & 104 & 38.5 & 140.4 & 44.5 & 11.5 & 0.0 & 100.0 & 0.0\\
\textsc{sachs} & 11 & 1197 & 3142.9 & 4442.1 & 28.5 & 243.6 & 0.0 & 100.0 & 0.0\\
\bottomrule
\end{tabular}
\end{table}

\emph{Exactness.} The values of $P^\star$ in Table~\ref{tab:real} hold for the tensors defined by the printed decimal data, read as exact fractions, and not only for the
computed rank tables. A rank modulo a prime can only be too small, so the optimum over a complete table of modular ranks is a lower bound for $P^\star$. For the networks this is the
table above. For the grids a separate program computed the ranks of all subsets modulo $2\,147\,483\,587$, ran the recurrence up to half of the modes and
joined the halves by complement symmetry. For the upper bound we took one optimal order per model and computed all its cut ranks over the rational numbers by
integer elimination. In all nine cases the exact cost of that order equals the lower bound. The same rational computation for the orders returned by
the TS rule under $50$ labelings confirms its overheads in the table. The remaining columns for the grids use numerical ranks with the cutoff stated at the beginning of
Section~\ref{sec:numerics}; these agreed with modular ranks on all subsets for $9$ and $14$ buses and on $20\,000$ random subsets for each of the larger grids.

\begin{figure}[htb]
\centering
\includegraphics[width=\textwidth]{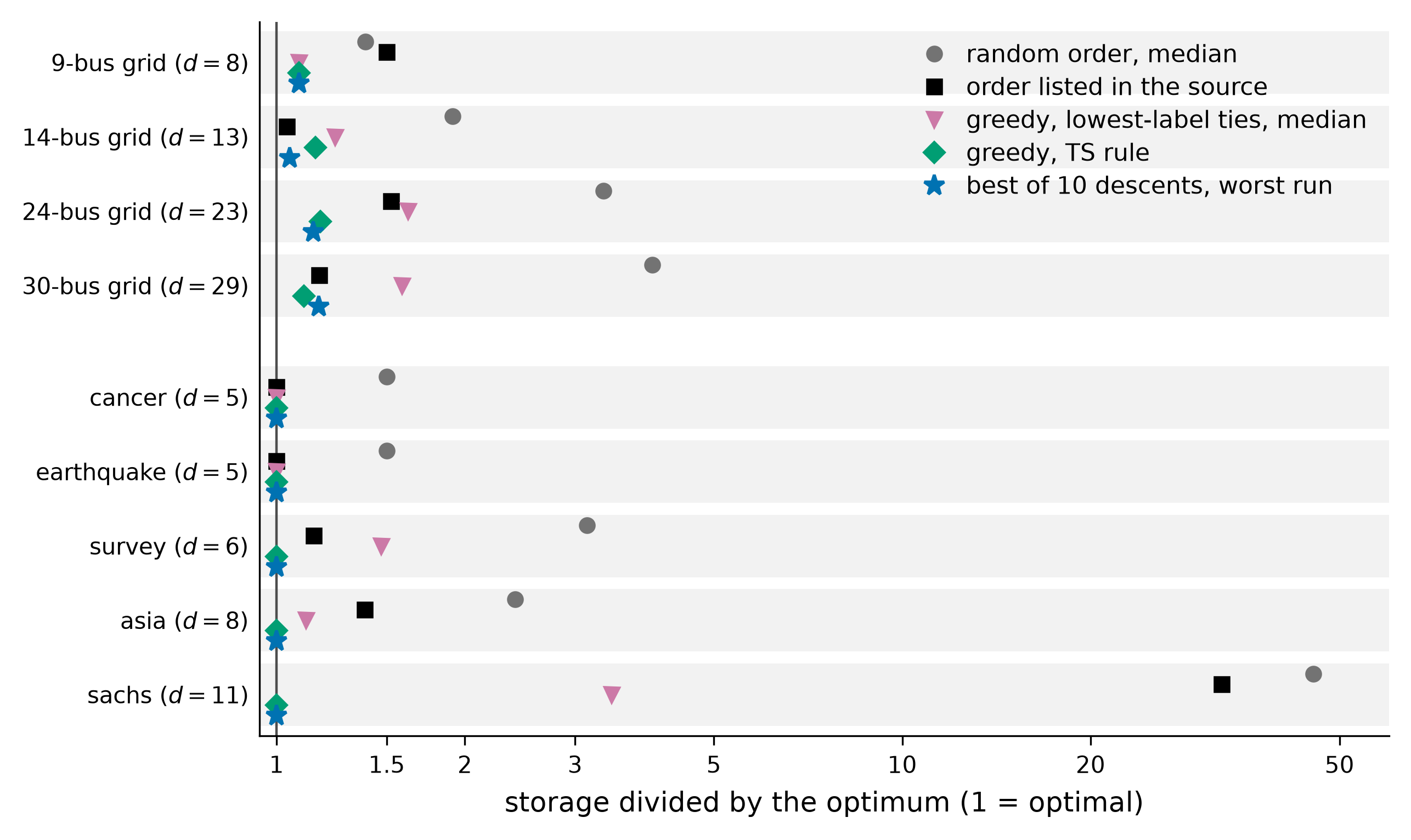}
\caption{Storage relative to the optimum for the published models of Table~\ref{tab:real} (logarithmic scale). Medians are over $200$ random
orders and $200$ random labelings. Stars show the worst of $200$ runs, each the best of ten insertion descents from random orders. Markers of one model are
shifted vertically for legibility.}
\label{fig:models}
\end{figure}

The order matters in these models (Figure~\ref{fig:models}). For \textsc{sachs}, with $3^{11}=177\,147$ entries, the optimal order needs $1197$ parameters, the listed alphabetical order
$38\,817$ and a random order typically more than $50\,000$. The two model classes separate the methods. For all five Bayesian networks the TS rule returns an
optimal order, although unlucky ties of the same criterion cost up to $707\%$ on \textsc{sachs}; the singular values resolve them
correctly. For \textsc{cancer} and \textsc{earthquake} every greedy branch is optimal, so these two do not test the rule. For the power grids it misses the optimum every time, by $9\%$ to $18\%$. In $1000$ runs per grid, beam search with $w=16$ always finds the optimum for $9$ and $14$ buses. For $24$ buses it finds it in $88\%$ of the runs, but the worst run is $48.5\%$ too high. For $30$ buses
it finds the optimum in fewer than $1\%$ of the runs, with a median overhead of $1.3\%$. The best of ten descents becomes less reliable as the grids grow and reaches the optimum in $7.5\%$ of the runs for
$30$ buses. Inexpensive methods are thus often close here, but only the exact method shows how close. The search of Proposition~\ref{prop:half} found $P^\star=3654$ for the $24$-bus
grid with $19\%$ of the ranks and $P^\star=4986$ for the $30$-bus grid with $9\%$ of the ranks. The search alone took $29$ and $950$ seconds, measured once; this excludes the $20$ insertion descents that supplied its
starting bound and the exactness checks. The optimum is sensitive to coincidences in the data: with all tap ratios set to one, equal reactances lower some ranks and the $24$-bus optimum is $3573$.

Two caveats apply. The conditional probability tables of a Bayesian network are a smaller description than any TT here ($267$ numbers for \textsc{sachs}), so these
tensors test ordering and do not argue for storing such networks as TTs. And nine models, four of them quadratic, do not represent
applications in general.

\subsection{A small example outside the quadratic family}
\label{sec:d6example}
Let $d=6$, $n_j=2$, and let $X$ be a sum of random functions of two
variables over the edges $(i,j)$ with $i+j>7$. For each of $20$ random draws the
optimum is $P^\star=52$, and the $40$ greedy branches split into $16$ that
reach it and $24$ that end at $62$, an overhead of $19.2\%$. The lowest-label
rule ends at $62$. The example shows that ties matter for small tensors too; it
is not a failure of all branches. In a search over five generators with $d\le6$ we found about $1100$ tensors on which
the lowest-label rule fails, and each of them has an optimal branch.
Theorem~\ref{thm:blocks2} supplies tensors without one for every $d\ge8$ that splits into two or more blocks of size at least four.

\subsection{Cost}
\label{sec:tableC}
With the closed form, the complete rank table for $d=20$ took $2.3$ to $5.9$
seconds and the recurrence $0.3$ to $0.5$ seconds, against $0.02$ to $0.04$
seconds for one run of the TS rule on the same closed-form singular values (Python with
NumPy, one thread per instance, four instances run side by side in a cloud
container). These are separate timings of the components, each measured once; they exclude the checks and indicate magnitudes only. The exact method is about two orders of
magnitude more expensive here. The gap is larger when ranks must be computed
from the tensor, because the exact method needs $2^{d-1}-1$ of them and a
greedy method $O(d^2)$. For very small $d$ the costs are comparable.

\begin{figure}[htb]
\centering
\includegraphics[width=\textwidth]{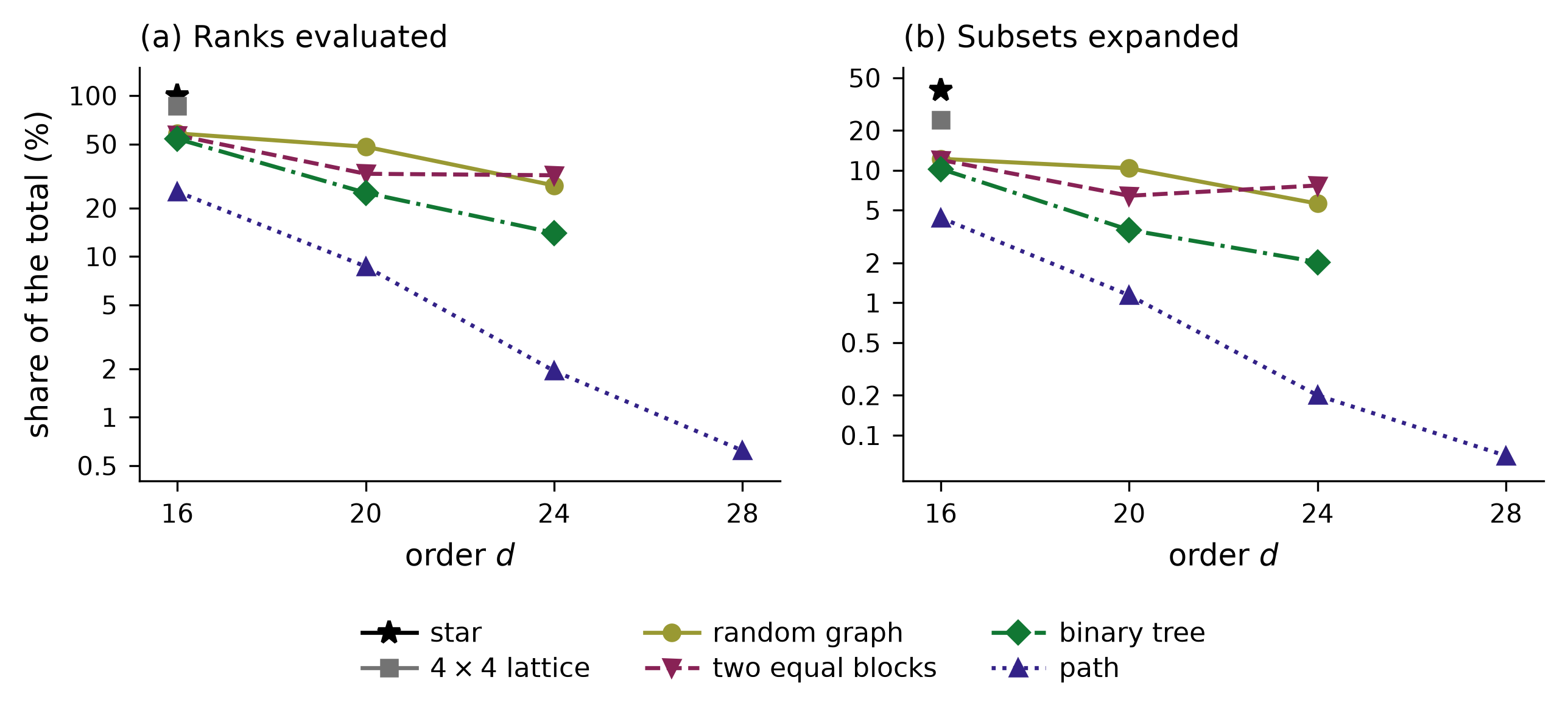}
\caption{Share of ranks and subsets that the half-cost search needs on the nine-point grid (logarithmic scale), one Gaussian draw per point. The
points at $d=16$ include runs that Table~\ref{tab:half} does not list. Star and lattice were run at $d=16$ only.}
\label{fig:halfcost}
\end{figure}

The search of Proposition~\ref{prop:half} lowers this cost by an amount that depends on the couplings
(Table~\ref{tab:half} and Figure~\ref{fig:halfcost}). It returned the optimum of the full recurrence in all $28$ cases with $d\le20$.
For chains and trees it expands a few percent of the subsets at $d=20$, and it solves a chain with $d=28$ after $0.62\%$ of the rank
evaluations. For a star, where every cut has rank three on this grid and all orders cost the same, it needs every rank. For random graphs at $d=20$ it saves only
about half of them.

\begin{table}[htb]
\centering
\setlength{\belowcaptionskip}{6pt}
\caption{Half-cost search on the nine-point grid, one Gaussian draw per row. Percentages refer to all $2^d$ subsets and all $2^{d-1}-1$
ranks. For $d>20$ the full recurrence was not run.}
\label{tab:half}
\begin{tabular}{lrrrrrr}
\toprule
pattern & $d$ & $P^\star$ & subsets expanded & (\%) & ranks evaluated & (\%)\\
\midrule
star & 16 & 1188 & 26\,334 & 40.18 & 32\,767 & 100.0\\
$4\times4$ lattice & 16 & 3006 & 15\,742 & 24.02 & 28\,256 & 86.23\\
path & 20 & 1512 & 11\,979 & 1.14 & 45\,418 & 8.66\\
blocks $10+10$ & 20 & 3906 & 67\,411 & 6.43 & 171\,190 & 32.65\\
binary tree & 20 & 1926 & 37\,230 & 3.55 & 130\,390 & 24.87\\
random graph & 20 & 3339 & 108\,739 & 10.37 & 252\,208 & 48.1\\
path & 24 & 1836 & 33\,633 & 0.2 & 162\,984 & 1.94\\
path & 28 & 2160 & 185\,176 & 0.07 & 838\,197 & 0.62\\
binary tree & 24 & 2439 & 341\,011 & 2.03 & 1\,175\,660 & 14.01\\
blocks $12+12$ & 24 & 5922 & 1\,289\,383 & 7.69 & 2\,680\,674 & 31.96\\
random graph & 24 & 4635 & 941\,442 & 5.61 & 2\,318\,323 & 27.64\\
\bottomrule
\end{tabular}
\end{table}

\section{Discussion}
\label{sec:discussion}
\paragraph{When to use the exact method.} It is useful when $d$ is moderate, when
the ranks are cheap to obtain, or when a certified reference is needed to judge a
heuristic. When no certificate is required or $d$ is large, greedy ordering is
the practical choice. Its result should not be taken as it stands, however. Theorem~\ref{thm:blocks2} shows that on the two-point grid no
rule for ties can repair the selection itself, but moving modes afterwards can: for the block forms of
Table~\ref{tab:repair} with equal mode sizes one insertion descent from the greedy order was enough. We therefore recommend insertion
descent from the greedy order and from several random orders whenever cut ranks are affordable. On the $30$-bus grid of Table~\ref{tab:real} every inexpensive method we tried usually missed the optimum, and that is the situation the exact method is for. Exploring ties by a
beam of cheapest prefixes is weaker on the families where greedy fails for structural reasons.

\paragraph{Reporting greedy results.} A success rate obtained with one labeling
measures the labeling as well as the method. We recommend
random relabeling, or the full range over branches where it can be computed.

\paragraph{Cost of the cut ranks.} The number of cut ranks, $2^{d-1}-1$, is the bottleneck.
The closed form for quadratic forms takes $d$ from about $10$--$12$
with explicit unfoldings to $20$ in seconds. The search of Proposition~\ref{prop:half} skips most ranks when
good and bad cuts differ strongly, and few when they do not. Symmetry can reduce the state space further: for two
blocks the pair of placed-mode counts replaces the subset, and Figure~\ref{fig:greedy}a
reaches $d=200$. Similar reductions should exist for other structured
families, but each needs its own derivation.

\paragraph{Limitations.} The objective counts dense core entries of an exact TT. It
covers neither sparse cores nor a prescribed approximation error, for which the
prefix set need not be a sufficient state (Section~\ref{sec:approx}). Networks other than
chains are outside the scope. The analysis of greedy ordering concerns equal mode sizes
and quadratic forms with dense blocks or a chain; for other patterns and for unequal mode sizes we have experiments only. The published models of
Section~\ref{sec:real} are few, and they are evaluated at exact rank, without a truncation tolerance. Our hardness
result covers tensors defined by linear codes. For quadratic forms hardness is known for the largest rank \cite{ramya2025}, not for the storage.

\section{Conclusion}
Minimum-storage ordering of an exact tensor train is a shortest-path problem on
the lattice of mode subsets, and a standard dynamic program solves it once the
cut ranks are known. For quadratic forms on symmetric grids all cut ranks are available in
closed form. With them one can compute optimal orders at $d=20$ and
explain the behavior of greedy ordering. For generic dense blocks of size at least four on a two-point grid,
greedy selection by next rank fails for every tie-breaking rule, and for equal blocks of fixed size the loss factor grows at
least with the square of their number. On
finer grids it may succeed, but success depends on ties, and the
worst sequence of ties is, for large equal blocks, asymptotically as bad as any order. For tensors given implicitly by linear codes the
problem is NP-hard, so a polynomial-time exact method must use additional structure, unless $\mathrm{P}=\mathrm{NP}$. In our experiments insertion moves repair most of the loss, without a guarantee. On tensors built from published models, greedy ordering by the TS rule was optimal for five small Bayesian networks and $9$ to $18\%$ above the optimum for four power grids. The natural
next steps are a greedy or local method with a proven approximation factor, lower bounds that prune the subset lattice beyond the
half-cost search, and algorithms for a prescribed error.

\section*{Data availability}
The power-grid models of Section~\ref{sec:real} are the test cases distributed with PYPOWER 5.1.21, and the Bayesian networks are those distributed with
pgmpy 0.1.25. Both packages are publicly available. All other tensors in this paper are synthetic.

\section*{Use of generative AI}
The authors used Claude (Anthropic) throughout this work, in both the research and the writing. The authors reviewed and edited the content and take full responsibility for it.

\section*{Acknowledgments}
The authors gratefully acknowledge the support of the Laboratory Directed Research and Development (LDRD) program of Los Alamos National Laboratory under project 20260495ER. Los Alamos National Laboratory is operated by Triad National Security, LLC, for the National Nuclear Security Administration of the U.S. Department of Energy under Contract No.~89233218CNA000001.

\bibliographystyle{plainnat}
\bibliography{references}

\end{document}

%% file: figures/fig_tt_ordering.tex
\begin{tikzpicture}[
  font=\footnotesize,
  core/.style={circle,draw,thick,fill=white,minimum size=6mm,inner sep=0pt},
  setnode/.style={rounded corners=2pt,draw=black!55,minimum width=11.5mm,minimum height=5mm,inner sep=1pt,font=\scriptsize},
  rone/.style={fill=white}, rn/.style={fill=black!12}, rnn/.style={fill=black!32},
  bad/.style={draw=ttbad,line width=1.5pt,dash pattern=on 4pt off 2pt},
  good/.style={draw=ttgood,line width=1.5pt}]
\definecolor{ttgood}{RGB}{0,90,170}
\definecolor{ttbad}{RGB}{200,75,0}
\node[anchor=west] at (-0.5,3.0) {\textbf{(a)} Two orders of one tensor};
\foreach \y/\sty/\ord/\cost/\ma/\mb/\mc/\md/\ra/\rb/\wa/\wb in {
  1.6/ttbad/{(1,2,3,4)}/{2n^2+2n^4}/1/2/3/4/n/n^2/1.2pt/3.4pt,
  -1.2/ttgood/{(1,3,2,4)}/{4n^2}/1/3/2/4/n/1/1.2pt/0.4pt}{
  \node[anchor=west,text=\sty] at (-0.5,\y+0.75) {$\pi=\ord$};
  \draw[line width=\wa] (0,\y) -- node[above]{$\ra$} (1.45,\y);
  \draw[line width=\wb] (1.45,\y) -- node[above]{$\rb$} (2.9,\y);
  \draw[line width=\wa] (2.9,\y) -- node[above]{$\ra$} (4.35,\y);
  \foreach \x/\m in {0/\ma,1.45/\mb,2.9/\mc,4.35/\md}{
    \draw[thick] (\x,\y) -- (\x,\y-0.7) node[below,inner sep=2pt]{$i_{\m}$};
    \node[core,draw=\sty] at (\x,\y) {};}
  \node[anchor=west] at (-0.5,\y-1.3) {storage $\cost$};}
\begin{scope}[xshift=6.1cm]
\node[anchor=west] at (-0.5,3.0) {\textbf{(b)} Orders as paths through the subsets of modes};
\node[setnode,rone] (e) at (0,0) {$\varnothing$};
\foreach \a/\y in {1/1.5,2/0.5,3/-0.5,4/-1.5}
  \node[setnode,rn] (s\a) at (2.1,\y) {$\{\a\}$};
\foreach \a/\b/\y/\r in {1/2/2.25/rnn,1/3/1.35/rone,1/4/0.45/rnn,2/3/-0.45/rnn,2/4/-1.35/rone,3/4/-2.25/rnn}
  \node[setnode,\r] (s\a\b) at (4.2,\y) {$\{\a,\b\}$};
\foreach \a/\b/\c/\y in {1/2/3/1.5,1/2/4/0.5,1/3/4/-0.5,2/3/4/-1.5}
  \node[setnode,rn] (s\a\b\c) at (6.3,\y) {$\{\a,\b,\c\}$};
\node[setnode,rone] (f) at (8.4,0) {$[4]$};
\begin{scope}[on background layer]
\foreach \u/\v in {e/s2,e/s3,e/s4,s1/s14,s2/s12,s2/s23,s2/s24,s3/s13,s3/s23,s3/s34,s4/s14,s4/s24,s4/s34,
  s12/s124,s13/s134,s14/s124,s14/s134,s23/s123,s23/s234,s24/s124,s24/s234,s34/s134,s34/s234,s124/f,s134/f,s234/f}
  \draw[black!30] (\u.east) -- (\v.west);
\draw[bad] ([yshift=1.1pt]e.east) -- ([yshift=1.1pt]s1.west);
\draw[good] ([yshift=-1.1pt]e.east) -- ([yshift=-1.1pt]s1.west);
\draw[bad] (s1.east) -- (s12.west); \draw[bad] (s12.east) -- (s123.west);
\draw[good] (s1.east) -- (s13.west); \draw[good] (s13.east) -- (s123.west);
\draw[bad] ([yshift=1.1pt]s123.east) -- ([yshift=1.1pt]f.west);
\draw[good] ([yshift=-1.1pt]s123.east) -- ([yshift=-1.1pt]f.west);
\end{scope}
\foreach \x/\r/\t in {1.3/rone/1,3.6/rn/n,5.9/rnn/{n^2}}{
  \node[setnode,\r,minimum width=5mm,minimum height=3.5mm] at (\x,-3.0) {};
  \node[anchor=west] at (\x+0.3,-3.0) {$r(S)=\t$};}
\end{scope}
\end{tikzpicture}

%% file: main.bbl
\begin{thebibliography}{35}
\providecommand{\natexlab}[1]{#1}
\providecommand{\url}[1]{\texttt{#1}}
\expandafter\ifx\csname urlstyle\endcsname\relax
  \providecommand{\doi}[1]{doi: #1}\else
  \providecommand{\doi}{doi: \begingroup \urlstyle{rm}\Url}\fi

\bibitem[Adak et~al.(2026)Adak, Alexandrov, Boureima, Chinomona, Dai, Danis,
  Eren, Korobkin, Rasmussen, Somasundaram, Tran, and Truong]{thor2026}
Dibyendu Adak, Boian Alexandrov, Ismael Boureima, Rujeko Chinomona, William
  Dai, Engin Danis, Maksim Eren, Oleg Korobkin, Kim Rasmussen, Rahul
  Somasundaram, Quoc~Thai Tran, and Duc Truong.
\newblock Tensors for high-dimensional object representation ({THOR}).
\newblock Software, version 1.0.0, Zenodo, doi:10.5281/zenodo.20030216, 2026.
\newblock URL \url{https://github.com/lanl/thor}.

\bibitem[Ballani and Grasedyck(2014)]{ballani2014tree}
Jonas Ballani and Lars Grasedyck.
\newblock Tree adaptive approximation in the hierarchical tensor format.
\newblock \emph{SIAM Journal on Scientific Computing}, 36\penalty0
  (4):\penalty0 A1415--A1431, 2014.
\newblock \doi{10.1137/130926328}.

\bibitem[Bhargava et~al.(2024)Bhargava, Dutta, Ghosh, and Tengse]{bhargava2024}
Vishwas Bhargava, Pranjal Dutta, Sumanta Ghosh, and Anamay Tengse.
\newblock The complexity of order-finding for {ROABPs}.
\newblock arXiv preprint arXiv:2411.18981, 2024.

\bibitem[Bodlaender et~al.(2012)Bodlaender, Fomin, Koster, Kratsch, and
  Thilikos]{bodlaender2012}
Hans~L. Bodlaender, Fedor~V. Fomin, Arie M. C.~A. Koster, Dieter Kratsch, and
  Dimitrios~M. Thilikos.
\newblock A note on exact algorithms for vertex ordering problems on graphs.
\newblock \emph{Theory of Computing Systems}, 50\penalty0 (3):\penalty0
  420--432, 2012.
\newblock \doi{10.1007/s00224-011-9312-0}.

\bibitem[Chen et~al.(2024)Chen, Lu, and Zhang]{chen2024recovery}
Ziang Chen, Jianfeng Lu, and Anru~R. Zhang.
\newblock One-dimensional tensor network recovery.
\newblock \emph{SIAM Journal on Matrix Analysis and Applications}, 45\penalty0
  (3):\penalty0 1217--1244, 2024.
\newblock \doi{10.1137/23M159888X}.

\bibitem[Chinomona et~al.(2026)Chinomona, Adak, Barham, Truong, Roberts,
  Rasmussen, and Alexandrov]{chinomona2026}
Rujeko Chinomona, Dibyendu Adak, William~J. Barham, Duc~P. Truong, Nathan~V.
  Roberts, Kim~{\O}. Rasmussen, and Boian~S. Alexandrov.
\newblock A tensor-train discontinuous {Galerkin} method for the
  {Vlasov--Maxwell} system.
\newblock arXiv preprint arXiv:2607.08936, 2026.

\bibitem[Dupuy and Friesecke(2021)]{dupuy2021inversion}
Mi-Song Dupuy and Gero Friesecke.
\newblock Inversion symmetry of singular values and a new orbital ordering
  method in tensor train approximations for quantum chemistry.
\newblock \emph{SIAM Journal on Scientific Computing}, 43\penalty0
  (1):\penalty0 B108--B131, 2021.
\newblock \doi{10.1137/20M1320122}.

\bibitem[Florido-Llin{\`a}s et~al.(2025)Florido-Llin{\`a}s, Alhambra, Trivedi,
  Schuch, P{\'e}rez-Garc{\'i}a, and Cirac]{florido2024}
Marta Florido-Llin{\`a}s, {\'A}lvaro~M. Alhambra, Rahul Trivedi, Norbert
  Schuch, David P{\'e}rez-Garc{\'i}a, and J.~Ignacio Cirac.
\newblock The product structure of matrix product states under permutations.
\newblock \emph{PRX Quantum}, 6\penalty0 (4):\penalty0 040338, 2025.
\newblock \doi{10.1103/8sbs-t24w}.

\bibitem[Friedman and Supowit(1990)]{friedman1990}
Steven~J. Friedman and Kenneth~J. Supowit.
\newblock Finding the optimal variable ordering for binary decision diagrams.
\newblock \emph{IEEE Transactions on Computers}, 39\penalty0 (5):\penalty0
  710--713, 1990.
\newblock \doi{10.1109/12.53586}.

\bibitem[{gourav18dart}(n.d.)]{ttmodeopt}
{gourav18dart}.
\newblock tt-mode-opt: beam-search extension of a tensor-train mode-ordering
  method.
\newblock GitHub repository, n.d.
\newblock URL \url{https://github.com/gourav18dart/tt-mode-opt}.
\newblock Accessed December 2026.

\bibitem[Grasedyck(2010)]{grasedyck2010hierarchical}
Lars Grasedyck.
\newblock Hierarchical singular value decomposition of tensors.
\newblock \emph{SIAM Journal on Matrix Analysis and Applications}, 31\penalty0
  (4):\penalty0 2029--2054, 2010.
\newblock \doi{10.1137/090764189}.

\bibitem[Guo et~al.(2026)Guo, Deshpande, Wang, Kiedrowski, and
  Gorodetsky]{guo2026hierarchical}
Zheng Guo, Aditya Deshpande, Xinyu Wang, Brian~C. Kiedrowski, and Alex~A.
  Gorodetsky.
\newblock Hierarchical search of tree tensor networks for high-dimensional
  data.
\newblock \emph{Journal of Computational Physics}, page 115230, 2026.
\newblock \doi{10.1016/j.jcp.2026.115230}.
\newblock arXiv:2603.27856.

\bibitem[Hashemizadeh et~al.(2020)Hashemizadeh, Liu, Miller, and
  Rabusseau]{hashemizadeh2020adaptive}
Meraj Hashemizadeh, Michelle Liu, Jacob Miller, and Guillaume Rabusseau.
\newblock Adaptive learning of tensor network structures.
\newblock \emph{arXiv preprint arXiv:2008.05437}, 2020.
\newblock \doi{10.48550/arXiv.2008.05437}.
\newblock URL \url{https://arxiv.org/abs/2008.05437}.

\bibitem[Held and Karp(1962)]{heldkarp1962}
Michael Held and Richard~M. Karp.
\newblock A dynamic programming approach to sequencing problems.
\newblock \emph{Journal of the Society for Industrial and Applied Mathematics},
  10\penalty0 (1):\penalty0 196--210, 1962.
\newblock \doi{10.1137/0110015}.

\bibitem[Hikihara et~al.(2023)Hikihara, Ueda, Okunishi, Harada, and
  Nishino]{hikihara2023automatic}
Toshiya Hikihara, Hiroshi Ueda, Kouichi Okunishi, Kenji Harada, and Tomotoshi
  Nishino.
\newblock Automatic structural optimization of tree tensor networks.
\newblock \emph{Physical Review Research}, 5\penalty0 (1):\penalty0 013031,
  2023.
\newblock \doi{10.1103/PhysRevResearch.5.013031}.

\bibitem[Kashyap(2008)]{kashyap2008}
Navin Kashyap.
\newblock Matroid pathwidth and code trellis complexity.
\newblock \emph{SIAM Journal on Discrete Mathematics}, 22\penalty0
  (1):\penalty0 256--272, 2008.
\newblock \doi{10.1137/070691152}.

\bibitem[Kaya and Robert(2019)]{kaya2019computing}
Oguz Kaya and Yves Robert.
\newblock Computing dense tensor decompositions with optimal dimension trees.
\newblock \emph{Algorithmica}, 81\penalty0 (5):\penalty0 2092--2121, 2019.
\newblock \doi{10.1007/s00453-018-0525-3}.

\bibitem[Kazeev et~al.(2013)Kazeev, Reichmann, and Schwab]{kazeev2013}
Vladimir Kazeev, Oleg Reichmann, and Christoph Schwab.
\newblock Low-rank tensor structure of linear diffusion operators in the {TT}
  and {QTT} formats.
\newblock \emph{Linear Algebra and its Applications}, 438\penalty0
  (11):\penalty0 4204--4221, 2013.
\newblock \doi{10.1016/j.laa.2013.01.009}.

\bibitem[Kinjo et~al.(2025)Kinjo, Sakurai, Kishimoto, and Ohkubo]{kinjo2025}
Kayo Kinjo, Rihito Sakurai, Tatsuya Kishimoto, and Jun Ohkubo.
\newblock Permutation of tensor-train cores for computing moments on stochastic
  differential equations.
\newblock \emph{arXiv preprint arXiv:2504.10492}, 2025.
\newblock URL \url{https://arxiv.org/abs/2504.10492}.

\bibitem[Lauritzen and Spiegelhalter(1988)]{lauritzen1988}
S.~L. Lauritzen and D.~J. Spiegelhalter.
\newblock Local computations with probabilities on graphical structures and
  their application to expert systems.
\newblock \emph{Journal of the Royal Statistical Society: Series B},
  50\penalty0 (2):\penalty0 157--194, 1988.
\newblock \doi{10.1111/j.2517-6161.1988.tb01721.x}.

\bibitem[Legeza and S{\'o}lyom(2003)]{legeza2003entropy}
{\"O}.~Legeza and J.~S{\'o}lyom.
\newblock Optimizing the density-matrix renormalization group method using
  quantum information entropy.
\newblock \emph{Physical Review B}, 68\penalty0 (19):\penalty0 195116, 2003.
\newblock \doi{10.1103/PhysRevB.68.195116}.

\bibitem[Li et~al.(2022{\natexlab{a}})Li, Zeng, Tao, and
  Zhao]{li2022permutation}
Chao Li, Junhua Zeng, Zerui Tao, and Qibin Zhao.
\newblock Permutation search of tensor network structures via local sampling.
\newblock In \emph{Proceedings of the 39th International Conference on Machine
  Learning}, volume 162 of \emph{Proceedings of Machine Learning Research},
  pages 13106--13124, 2022{\natexlab{a}}.
\newblock URL \url{https://proceedings.mlr.press/v162/li22y.html}.

\bibitem[Li et~al.(2022{\natexlab{b}})Li, Candan, and Sapino]{li2022gtt}
Mao-Lin Li, K.~Sel{\c{c}}uk Candan, and Maria~Luisa Sapino.
\newblock {GTT}: Leveraging data characteristics for guiding the tensor train
  decomposition.
\newblock \emph{Information Systems}, 108:\penalty0 102047, 2022{\natexlab{b}}.
\newblock \doi{10.1016/j.is.2022.102047}.

\bibitem[Moritz et~al.(2005)Moritz, Hess, and Reiher]{moritz2005ordering}
Gerrit Moritz, Bernd~A. Hess, and Markus Reiher.
\newblock Convergence behavior of the density-matrix renormalization group
  algorithm for optimized orbital orderings.
\newblock \emph{The Journal of Chemical Physics}, 122\penalty0 (2):\penalty0
  024107, 2005.
\newblock \doi{10.1063/1.1824891}.

\bibitem[Oseledets(2011)]{oseledets2011tensor}
Ivan~V. Oseledets.
\newblock Tensor-train decomposition.
\newblock \emph{SIAM Journal on Scientific Computing}, 33\penalty0
  (5):\penalty0 2295--2317, 2011.
\newblock \doi{10.1137/090752286}.

\bibitem[Pohl(1969)]{pohl1969}
Ira Pohl.
\newblock Bi-directional and heuristic search in path problems.
\newblock Technical report, Stanford Linear Accelerator Center, 1969.

\bibitem[Ramya and Shastri(2025)]{ramya2025}
C.~Ramya and Pratik Shastri.
\newblock On the hardness of order finding and equivalence testing for
  {ROABPs}.
\newblock In \emph{45th IARCS Annual Conference on Foundations of Software
  Technology and Theoretical Computer Science (FSTTCS 2025)}, volume 360 of
  \emph{LIPIcs}, pages 49:1--49:13, 2025.
\newblock \doi{10.4230/LIPIcs.FSTTCS.2025.49}.

\bibitem[Rohrbach et~al.(2022)Rohrbach, Dolgov, Grasedyck, and
  Scheichl]{rohrbach2022}
Paul~B. Rohrbach, Sergey Dolgov, Lars Grasedyck, and Robert Scheichl.
\newblock Rank bounds for approximating {Gaussian} densities in the
  tensor-train format.
\newblock \emph{SIAM/ASA Journal on Uncertainty Quantification}, 10\penalty0
  (3):\penalty0 1191--1224, 2022.
\newblock \doi{10.1137/20M1314653}.

\bibitem[Sachs et~al.(2005)Sachs, Perez, Pe'er, Lauffenburger, and
  Nolan]{sachs2005}
Karen Sachs, Omar Perez, Dana Pe'er, Douglas~A. Lauffenburger, and Garry~P.
  Nolan.
\newblock Causal protein-signaling networks derived from multiparameter
  single-cell data.
\newblock \emph{Science}, 308\penalty0 (5721):\penalty0 523--529, 2005.
\newblock \doi{10.1126/science.1105809}.

\bibitem[Scutari(2010)]{scutari2010}
Marco Scutari.
\newblock Learning {Bayesian} networks with the {bnlearn} {R} package.
\newblock \emph{Journal of Statistical Software}, 35\penalty0 (3), 2010.
\newblock \doi{10.18637/jss.v035.i03}.

\bibitem[Tichavsk{\'y} and Straka(2025)]{tichavsky2025optimizing}
Petr Tichavsk{\'y} and Ond{\v{r}}ej Straka.
\newblock Optimizing the order of modes in tensor train decomposition.
\newblock \emph{IEEE Signal Processing Letters}, 32:\penalty0 1361--1365, 2025.
\newblock \doi{10.1109/LSP.2025.3552005}.

\bibitem[Watanabe et~al.(2025)Watanabe, Hikihara, and Ueda]{watanabe2025site}
Ryo Watanabe, Toshiya Hikihara, and Hiroshi Ueda.
\newblock Site-order optimization in the density matrix renormalization group
  via multi-site rearrangement.
\newblock \emph{arXiv preprint arXiv:2512.22021}, 2025.
\newblock URL \url{https://arxiv.org/abs/2512.22021}.

\bibitem[Zheng et~al.(2024)Zheng, Zhao, Zeng, Li, Zhao, Li, and
  Huang]{zheng2024svdinstn}
Yu-Bang Zheng, Xi-Le Zhao, Junhua Zeng, Chao Li, Qibin Zhao, Heng-Chao Li, and
  Ting-Zhu Huang.
\newblock {SVDinsTN}: A tensor network paradigm for efficient structure search
  from regularized modeling perspective.
\newblock In \emph{Proceedings of the IEEE/CVF Conference on Computer Vision
  and Pattern Recognition (CVPR)}, pages 26254--26263, 2024.
\newblock \doi{10.1109/CVPR52733.2024.02480}.
\newblock URL
  \url{https://openaccess.thecvf.com/content/CVPR2024/html/Zheng_SVDinsTN_A_Tensor_Network_Paradigm_for_Efficient_Structure_Search_from_CVPR_2024_paper.html}.

\bibitem[Zhu et~al.(2026)Zhu, Ren, and Liu]{zhu2026}
Zetong Zhu, Jiankang Ren, and Qianli Liu.
\newblock Full rank and the cost of ordering set-multilinear branching
  programs.
\newblock arXiv preprint arXiv:2612.30968, 2026.

\bibitem[Zimmerman et~al.(2011)Zimmerman, Murillo-S{\'a}nchez, and
  Thomas]{zimmerman2011}
Ray~Daniel Zimmerman, Carlos~Edmundo Murillo-S{\'a}nchez, and Robert~John
  Thomas.
\newblock {MATPOWER}: Steady-state operations, planning, and analysis tools for
  power systems research and education.
\newblock \emph{IEEE Transactions on Power Systems}, 26\penalty0 (1):\penalty0
  12--19, 2011.
\newblock \doi{10.1109/TPWRS.2010.2051168}.

\end{thebibliography}
